\documentclass[11pt,a4paper]{article}
\usepackage[T1]{fontenc}
\usepackage[utf8]{inputenc}
\usepackage{lmodern}
\usepackage[margin=1in]{geometry}
\usepackage{amsmath,amssymb}
\usepackage{graphicx}
\usepackage{microtype}
\usepackage{enumitem}
\usepackage[labelfont=bf,labelsep=period,font=small]{caption}
\usepackage[hidelinks]{hyperref}
\hypersetup{pdftitle={Plasticity, dynamical stability, and criticality as distinct coordinates of change},pdfauthor={Igor Branchi}}
\title{\textbf{Plasticity, dynamical stability, and criticality\\[2pt] as distinct coordinates of change}}
\author{Igor Branchi\thanks{Correspondence: igor.branchi@iss.it. ORCID: 0000-0003-4484-3598.}\\[6pt]
\normalsize Center for Behavioral Sciences and Mental Health,\\
\normalsize Istituto Superiore di Sanit\`a, Viale Regina Elena 299, 00161 Rome, Italy}
\date{December 2026}

\begin{document}
\maketitle

\begin{abstract}
Whether a contextual input changes a system depends not only on its direction and magnitude but also on the system's capacity to respond. I argue that this capacity requires three distinct coordinates: plasticity, the inverse of the configurational constraint on reconfiguration, dynamical stability, describing how rapidly perturbations decay or grow, and position relative to criticality, indicating the system's collective organization relative to change. Analytical results on network models of coupled elements yield five propositions. First, at fixed self-coupling and coupling architecture, plasticity regulates the barriers between alternative states below its optimal level, and the loss of internal coherence above it. Second, plasticity and stability can vary independently, so their combinations span a plane rather than a single trade-off axis. Third, plasticity and position relative to criticality carry complementary information: plasticity depends on the total magnitude of self- and cross-coupling, whereas criticality depends on their balance and organization. Even at criticality, plasticity can limit how much a contextual input changes the system. Fourth, under zero contextual bias, optimal plasticity, criticality and marginal stability coincide at the continuous onset of alternative collective states. Fifth, the same local stability can occur on both sides of optimal plasticity, so critical slowing down alone cannot establish whether an alternative stable state exists. Together, these coordinates characterize the capacity to respond in measurable terms and show that none alone, criticality included, determines whether a system can meet a given contextual demand. They provide a basis for interventions aimed at facilitating selected changes or preventing others.
\end{abstract}

\section{Author summary}

Why can the same stressful event precipitate depression in one person and leave another unaffected? Similar questions arise for lakes that suddenly turn turbid or banking networks that collapse. It is often suggested that systems poised near a critical threshold, between order and disorder, are best placed to change. Using mathematical models of interacting elements, I argue that this view is incomplete. How much a system can change, how quickly it recovers after a disturbance, and where it lies relative to the critical threshold are three different properties, here termed plasticity, dynamical stability and position relative to criticality. They can vary separately, and none of them alone tells whether a system will respond to a given demand. Two systems at the critical threshold can respond very differently to the same sustained input. Likewise, slower recovery after small disturbances, often used as a warning that a sudden shift is near, does not by itself show that an alternative state exists. Network-based measures of plasticity have already been linked to recovery from depression. Measuring the three properties together could help anticipate how systems respond to their context and design interventions that favor beneficial changes.

\section{Introduction}

The same input can reorganize one system and leave another unchanged. The same nutrient load can shift one lake into a turbid state while another remains clear~[\hyperlink{ref1}{1}], the same financial shock can trigger a cascade of failures in one banking network and be absorbed by another~[\hyperlink{ref2}{2}], or the same stressful event can precipitate depression in one person and not in another~[\hyperlink{ref3}{3}]. The capacity of a system to respond to contextual input depends on how the system is organized. This capacity is here termed permissive capacity, because organization can permit change without determining its direction~[\hyperlink{ref4}{4}].

Biological and cognitive systems must retain consolidated states while remaining capable of context-appropriate reconfiguration, a tension classically framed as the stability--plasticity dilemma~[\hyperlink{ref5}{5},\hyperlink{ref6}{6}]. This dilemma is commonly interpreted as a one-dimensional trade-off, in which greater plasticity comes at the cost of stability and greater stability at the cost of change~[\hyperlink{ref7}{7},\hyperlink{ref8}{8}]. I argue that this interpretation conflates two distinct system properties, both contributing to the system's permissive capacity. Plasticity, the capacity for change, is defined as the inverse of the configurational constraint on reconfiguration~[\hyperlink{ref9}{9}], whereas dynamical stability describes whether and how rapidly small perturbations of the current state decay or grow. Plasticity is a structural property, whereas dynamical stability also depends on damping and on the state the system occupies. In the network models considered here, these properties can vary independently, although they may covary because they share underlying determinants. Their possible combinations therefore form a two-dimensional space rather than being restricted to a single trade-off axis.

This two-dimensional space can be extended by a third coordinate, the position of the system relative to criticality, that is, the boundary between ordered and disordered dynamics~[\hyperlink{ref10}{10},\hyperlink{ref11}{11}]. Operating near criticality has been associated with maximal dynamic range and efficient information transmission~[\hyperlink{ref12}{12--14}].

The present article extends the theoretical framework I developed in previous work, which encompasses the proposal that plasticity enables change without determining its direction~[\hyperlink{ref15}{15}], the conceptualization and mathematical formalization of plasticity as a network-level property~[\hyperlink{ref16}{16--18}], and the distinction between the permissive role of system organization and the instructive role of context~[\hyperlink{ref4}{4}]. Here I examine plasticity, dynamical stability, and position relative to criticality as distinct but interrelated coordinates of permissive capacity. The aim is to clarify what each contributes to change and how their relationships inform the selection of operating regimes and interventions in relation to contextual demands.

\section{Results}

\subsection{Definitions}

\subsubsection{Plasticity}

Plasticity refers to a system's capacity for change, where change denotes any transition of a system from one state to another~[\hyperlink{ref15}{15},\hyperlink{ref16}{16},\hyperlink{ref18}{18}]. It is defined as the inverse of the configurational constraint on reconfiguration. In network representations, this constraint arises from self-coupling and coupling between elements~[\hyperlink{ref9}{9}]. Plasticity is prospective: it is assessed before a transition occurs and is distinct from the change subsequently observed, from which plasticity has traditionally been inferred retrospectively~[\hyperlink{ref18}{18}]. Under weaker constraint, the same input can displace the system further from its current configuration and, where alternative states exist, make them easier to reach. These are consequences of plasticity, not part of its definition~[\hyperlink{ref9}{9}].

In a network, the relevant coefficients are the coupling between elements, \(w_{kl}\), and the intrinsic restoring coefficient, here termed self-coupling, of each element, \(a_{k}\), the static coefficient that constrains each element relative to its own reference state. When these contributions can be jointly realized, plasticity is
\[P = N/(\sum_{k}|a_{k}| + \sum_{k \neq l}|w_{kl}|)\]
where \(k\) and \(l\) index the network elements, \(N\) is the number of elements, and the second sum includes all off-diagonal entries of the coupling matrix, each counted once. For symmetric coupling, both reciprocal entries contribute to the constraint~[\hyperlink{ref9}{9}]. The denominator represents aggregate configurational constraint arising from self- and cross-coupling. In frustrated signed networks, configurational constraint is given by the jointly realizable coupling~[\hyperlink{ref9}{9}]. Context can shift the system's state without necessarily altering its plasticity, but it can also influence plasticity by modifying the configurational constraint, either directly or through the resulting reconfiguration.

Plasticity should be assessed at baseline, before the transition of interest, when the system occupies a stable state. In the reference landscape model, this state corresponds to a local minimum of the potential. Connectivity estimated during a transition may also reflect the ongoing change rather than plasticity alone~[\hyperlink{ref19}{19}]. Moreover, network coefficients estimated from observational data need not represent direct causal interactions, because they may include contributions induced by common external causes.

This operationalization has received empirical support in mental health, where higher network-based plasticity measured at baseline has been associated with an increased likelihood of subsequent transitions across mental states, such as transitions from depression to well-being and vice versa~[\hyperlink{ref19}{19--22}]. These studies estimated plasticity from network connectivity, following the form defined in previous work, without separating self-coupling from cross-coupling.

\subsubsection{Stability}

Stability refers to whether a perturbation of the state a system occupies is reabsorbed, persists, or grows. Formally, it is defined as minus the dominant Lyapunov exponent,
\[S = -\lim_{t \rightarrow \infty}(1/t)\ln(\lVert \delta x(t)\rVert /\lVert \delta x(0)\rVert ),\]
where \(\delta x\) denotes an infinitesimal perturbation evolving under the linearized dynamics. Positive \(S\) indicates exponential decay of perturbations, negative \(S\) indicates exponential growth, and \(S = 0\) indicates marginal stability, where exponential recovery is absent in the dominant mode. For sustained oscillations, the dominant transverse Lyapunov exponent is used~[\hyperlink{ref23}{23}]. This definition applies beyond equilibria, linear systems and potential landscapes. Because it concerns infinitesimal perturbations, \(S\) is local and does not determine the extent of the basin of attraction~[\hyperlink{ref24}{24}].

Near an equilibrium, \(S\) reduces to minus the real part of the dominant eigenvalue of the locally linearized dynamics, \(S = -\operatorname{Re}(\lambda_{\mathrm{dom}})\)~[\hyperlink{ref25}{25}]. Where the dynamics are governed by an overdamped gradient system with uniform damping, \(S\) is the smallest curvature of the occupied well divided by damping (see Methods). For equilibrium analyses, stability is evaluated with the contextual input held fixed.

\subsubsection{Position relative to criticality}

Criticality refers to the condition in which a system operates at the boundary between ordered and disordered dynamics. In the models considered here, criticality corresponds to the threshold at which the reference equilibrium loses linear stability under zero contextual bias. In extended systems, continuous phase transitions can also exhibit scale-free fluctuations and long-range correlations~[\hyperlink{ref10}{10},\hyperlink{ref26}{26},\hyperlink{ref27}{27}]. Although criticality originated in the study of phase transitions, it is now applied more broadly to complex systems, from sandpiles to the brain and collective animal behavior~[\hyperlink{ref11}{11},\hyperlink{ref28}{28},\hyperlink{ref29}{29}].

This threshold is identified by the branching value \(\sigma\), which reflects the balance between two competing tendencies. First, coupling makes the elements drive one another, and the strength of this collective drive is given by the largest real part of the eigenvalues of \(W\), \(\lambda_{\max}(W)\). Second, the restoring coefficient pulls each element back to rest. When all elements share the same intrinsic restoring coefficient \(a\), the branching value is their ratio, \(\sigma = \lambda_{\max}(W)/a\), and the threshold \(\sigma = 1\) is where the two balance. With heterogeneous restoring coefficients, the branching value generalizes to \(\sigma = \lambda_{\max}(D^{-1}W)\), where \(D = \operatorname{diag}(a_{1},\ldots,a_{N})\), so that each row of \(W\) is divided by the restoring coefficient of its element. For non-negative coupling, with response slopes normalized to one at the reference equilibrium, \(\sigma = 1\) marks exactly the threshold at which the Jacobian \(( -D + W)/\gamma\), where \(\gamma\) is the uniform damping coefficient, loses linear stability. \(\sigma\) summarizes the coupling architecture in a single number, its leading eigenvalue relative to the restoring coefficients. Additional features of the architecture, such as the full spectrum and the eigenvectors, can further shape how change unfolds.

\subsection{Network models}

Two classes of models are used. The first is a network of \(N\) monostable elements with restoring coefficients, a coupling matrix \(W\) and a saturating response function. It is used, directly or through its linearization at rest, for results that hold for networks of arbitrary size. The second is the gradient model of two symmetrically coupled elements, whose potential can be written explicitly and reduces near threshold to the cusp normal form. It is used for the explicit landscapes and numerical examples. Near threshold, the results on local stability and hysteresis extend to networks without a potential, including networks with asymmetric coupling, under the conditions specified in Methods.

\subsection{Plasticity across the critical threshold}

The first proposition advanced here is that, along a coupling ray, where cross-coupling weights are scaled together at fixed self-coupling, plasticity regulates the height of barriers between alternative collective states below its system-specific optimum and the loss of internal collective coherence, hereafter internal coherence, above it. Along the symmetric reference transition, this optimum coincides with criticality. In networks, plasticity is the inverse of the aggregate configurational constraint arising from self-coupling, which anchors individual elements, and cross-coupling, which generates collective interactions. The branching value \(\sigma\) indexes the effective strength of cross-coupling relative to self-coupling. Along this ray, \(\sigma\) decreases as plasticity increases and crosses the critical threshold, \(\sigma = 1\), at the optimum~[\hyperlink{ref18}{18}]. Plasticity therefore lies below its optimum when \(\sigma > 1\) and above it when \(\sigma < 1\).

Above threshold \((\sigma > 1)\) and under zero contextual bias, alternative collective states exist, separated by barriers. Increasing plasticity along the coupling ray lowers these barriers, making alternatives more accessible.

At threshold (\(\sigma = 1\)) the barriers vanish and the alternative states coalesce. This point marks optimal plasticity, \(P_{\mathrm{opt}}\). Optimality here is structural, not a universal maximum of performance or adaptability.

Below threshold \((\sigma < 1)\), no alternative stable state exists in networks with linear self-restoring dynamics, non-negative coupling, and monotonically increasing responses whose slope is maximal at rest (see Methods). With coupling of mixed sign, the same guarantee holds if \(\sigma\) computed from the absolute weights is below 1. As non-negative cross-coupling weakens, the elements pull one another along less, and internal coherence can progressively weaken~[\hyperlink{ref18}{18}]. The increased plasticity thus allows the elements to vary more independently, while their collective responsiveness declines. In systems whose elements have alternative stable states of their own, however, weaker coupling can also allow parts to adopt and maintain different functional states. For two bistable elements, for instance, stable configurations in which the elements occupy different states persist under sufficiently weak coupling, provided their uncoupled equilibria are linearly asymptotically stable~[\hyperlink{ref30}{30}].

Functional benefits of operating near criticality, including a large repertoire of activity patterns and flexible behavior, have been widely reported. These are generally read as properties that criticality endows~[\hyperlink{ref11}{11},\hyperlink{ref13}{13},\hyperlink{ref31}{31}]. Here the focus shifts from what criticality enables to how criticality emerges. Previous work already proposed that, with plasticity defined through cross-coupling alone, and with self-coupling and network architecture implicitly fixed, criticality is encountered along the plasticity gradient~[\hyperlink{ref18}{18}]. The present definition extends that formulation by including self-coupling, and proposes that the position relative to criticality depends on the balance between cross- and self-coupling and on the organization of cross-coupling.

\subsection{The plasticity-stability plane}

The second proposition of the present article is that plasticity and stability are separate coordinates. Consider \(N\) elements coupled through a matrix \(W\) of structural coupling coefficients, with each element also held to its own rest state by its intrinsic dynamics. At the reference equilibrium, the response of the system to small perturbations is governed by the Jacobian, \(J = (A + W)/\gamma\). Here \(A\) collects the intrinsic restoring terms, \(W\) the coupling between elements, and \(\gamma\) is a uniform damping that scales the rate of response. Plasticity depends on the total magnitude of the static coefficients in \(A\) and \(W\), whereas stability depends on the full Jacobian, and hence also on how the constraint is divided between \(A\) and \(W\) and on damping. As illustrated in Methods, even at fixed damping, changing the intrinsic terms and coupling can modify stability while preserving plasticity, or modify plasticity while preserving stability. Damping provides an additional way to change stability without altering the landscape or plasticity. The constructions themselves are elementary. Their implication for the stability--plasticity dilemma is not: neither coordinate is fixed by the other, and their combinations span a plane rather than a single axis.

\begin{figure}[!tbp]
\centering
\includegraphics[trim=48 431 49 29,clip,width=\textwidth]{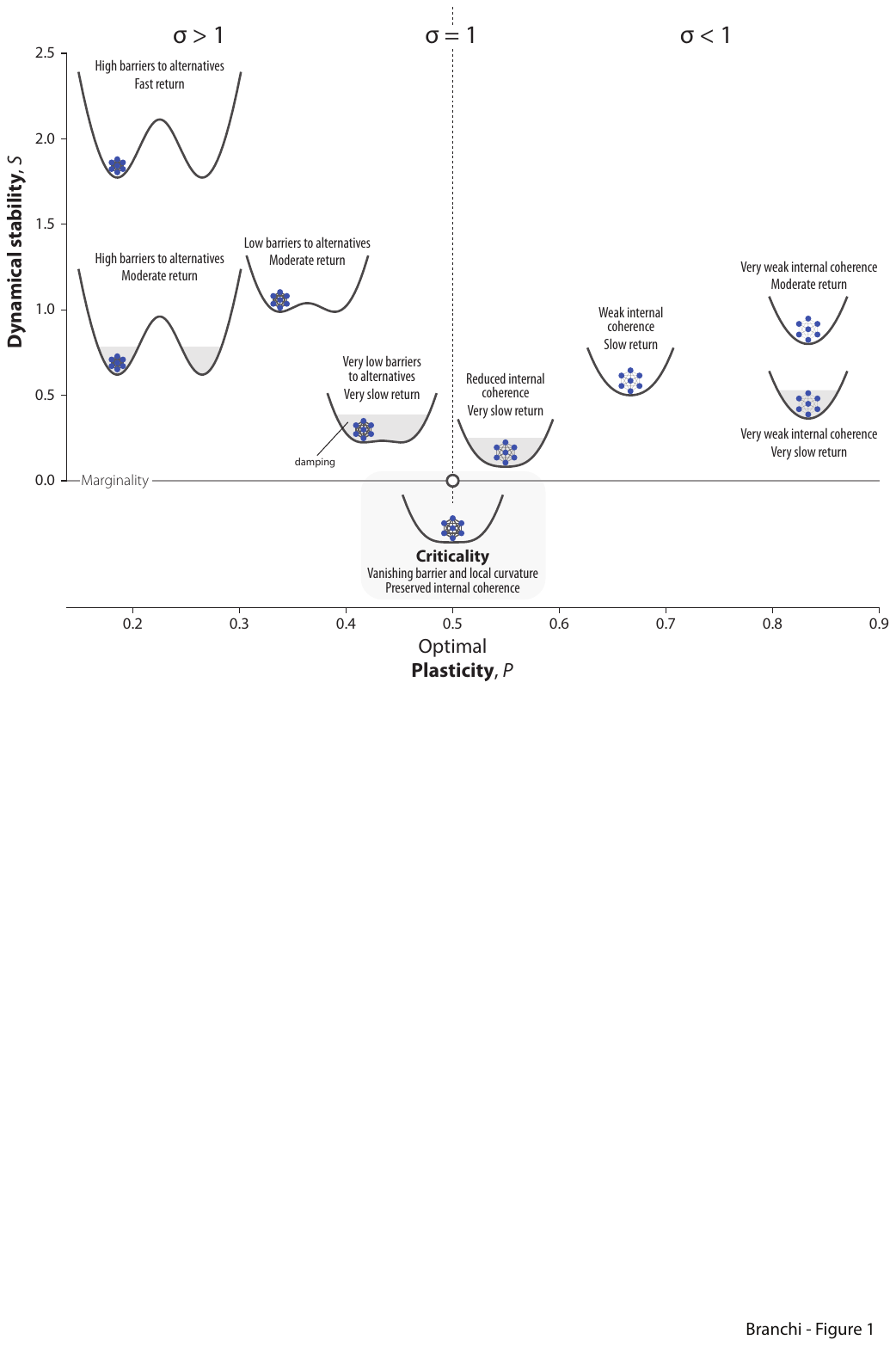}
\caption{\textbf{The plasticity--stability plane.} Each point represents one system in one occupied state, characterized by its plasticity and its dynamical stability. The plane is not a phase portrait. Only stable equilibria and their marginal limit are shown, so that stability is bounded below by zero. The figure illustrates a single family of systems with zero contextual bias, fixed coupling architecture, and fixed self-coupling, that is, the restoring coefficient of each element. Landscapes illustrate four regimes, each at two levels of plasticity, and the critical point. They are computed from the two-element model without contextual input, with self-coupling \(a = 1\) (see Methods), and are drawn on the same scale. The plasticity and stability of each system are read at the center of its landscape, which is the top of the barrier for \(\sigma > 1\) and the bottom of the well for \(\sigma < 1\). Below optimal plasticity, where \(\sigma > 1\), the system is a coherent object, drawn as tightly linked elements, and as plasticity increases the barriers to its alternatives become lower and the occupied well flatter. Above optimal plasticity, where \(\sigma < 1\), no alternative state exists and internal coherence progressively weakens as plasticity rises, as illustrated by the weakening links between elements, while the occupied well becomes steeper again. The two leftmost systems share plasticity and landscape and differ only in damping, which is higher where the well is filled in grey (\(\gamma = 2.2\) instead of \(\gamma = 1\)), and hence in how fast the system returns after a perturbation. The same holds for the two rightmost systems. At constant damping, stability decreases as plasticity approaches its optimum. At optimal plasticity, \(P = P_{\mathrm{opt}}\), the barrier and the local curvature of the occupied well vanish together, so that stability is marginal whatever the damping. This point, marked by the open circle, lies on the lower edge of the plane and corresponds to criticality. Its landscape is shown below the edge for clarity. Optimal plasticity equals 0.5 here because \(a = 1\). Networks of seven elements have the same plasticity and \(\sigma\) as the corresponding landscape. Darker and thicker links indicate a higher correlation between elements, computed over the whole landscape in the limit of weak noise. This correlation is 1 for \(\sigma \geq  1\) and decreases to 0.43, 0.14 and 0.04 as plasticity rises above its optimum. Distances between elements are proportional to the computed spread of their differences (see Methods).}
\label{fig:1}
\end{figure}

Each point of the plane (Fig~\ref{fig:1}) describes one system in one occupied state: its plasticity \(P\), the inverse of the configurational constraint on reconfiguration, and the stability \(S\) of the same state. The plane represents system properties rather than a phase portrait: paths through it describe changes in these properties, not trajectories of the system's state. Across different structural families, however, the same values of \(P\) and \(S\) need not correspond to the same balance between self- and cross-coupling, the same coupling architecture, or the same position relative to criticality.

\begin{figure}[!tbp]
\centering
\includegraphics[trim=40 471 28 94,clip,width=\textwidth]{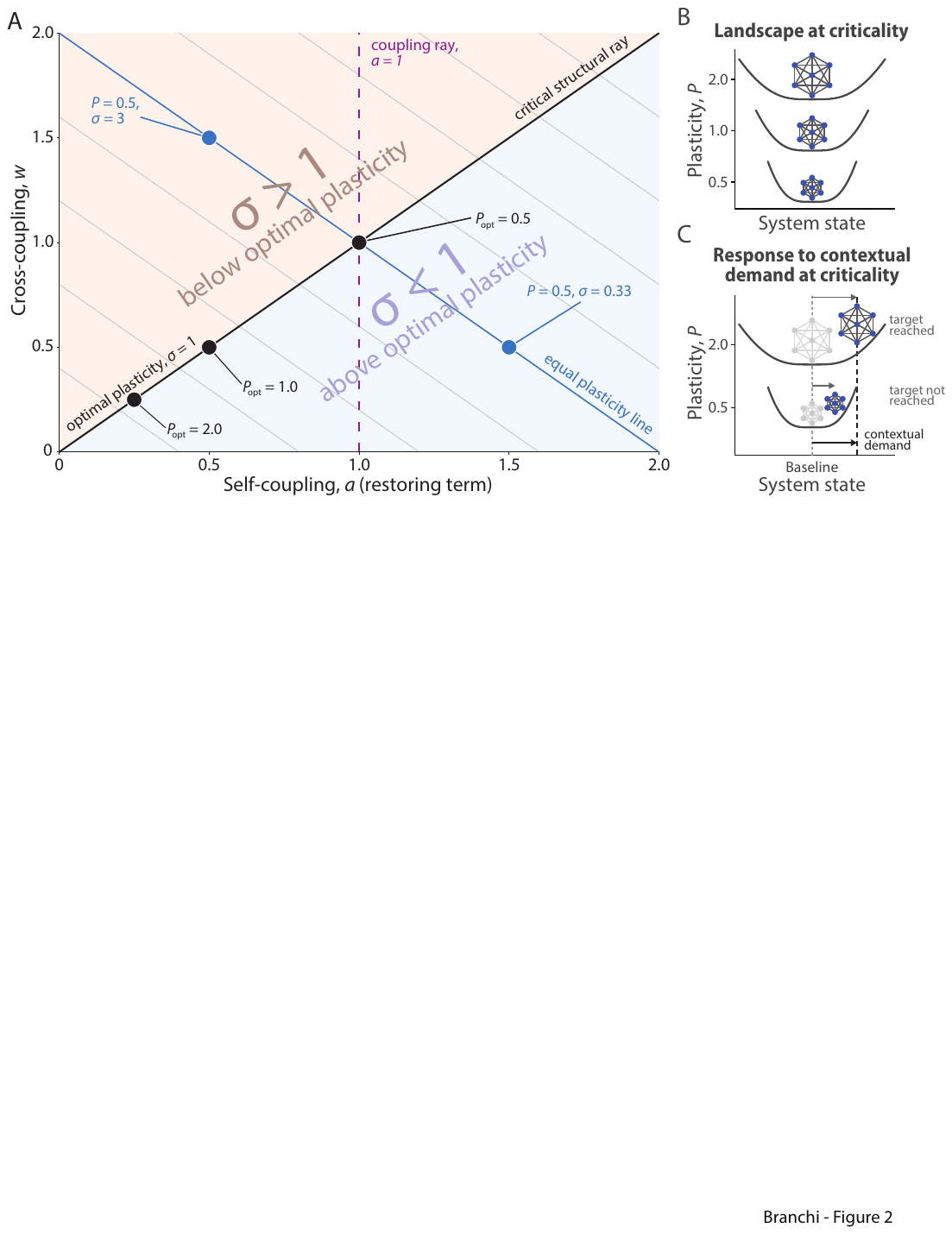}
\caption{\textbf{Amount of constraint and balance between self- and cross-coupling.} (A) Plane of self-coupling \(a\) and cross-coupling \(w\) for the two-element symmetric reference network, with \(P = 1/(a + w)\) and \(\sigma = w/a\). Grey lines are lines of equal plasticity, \(a + w = 1/P\), and the highlighted line corresponds to \(P = 0.5\). The diagonal \(w = a\) marks the critical threshold, \(\sigma = 1\), where plasticity is optimal. Above it, where \(\sigma > 1\), in orange, plasticity is below its optimum and alternative states exist. Below it, where \(\sigma < 1\), in blue, plasticity is above its optimum, the system has a single stable state, and internal coherence progressively weakens as cross-coupling decreases at fixed self-coupling. Every line through the origin is a structural ray, along which \(a\) and \(w\) are scaled together, so that \(\sigma\) is fixed while \(P\) changes. The diagonal is the critical structural ray. The dashed vertical line is a coupling ray, \(a = 1\), along which only \(w\) changes, so that both \(\sigma\) and \(P\) change. Blue points have the same plasticity, \(P = 0.5\), but lie on opposite sides of the threshold, at \(\sigma = 3\) and \(\sigma = 1/3\). Black points all lie at the threshold but differ in plasticity, \(P = 2\), \(P = 1\) and \(P = 0.5\). The last has the same plasticity as the blue points. (B) Landscapes of the three critical systems marked by the black points in (A), computed from the two-element model without contextual input (see Methods) and drawn on the same scale. None has a barrier, and all have zero curvature at the reference state. Along the critical structural ray, however, nonlinear restoring terms make the landscape rise more steeply away from this state as plasticity decreases. Networks of seven elements have the same plasticity and \(\sigma\) as the corresponding landscape and are drawn as in Fig~\ref{fig:1}, on the same scale. (C) Responses of two of these systems, with \(P = 2\) and \(P = 0.5\), to the same sustained contextual input (\(h = 0.253\)), computed from the same model. The curves are their landscapes without contextual input. Light grey networks mark the baseline, and the grey arrows indicate the resulting displacements from the baseline (grey dashed line) toward the target state required by the context (black dashed line). The target is set at the state reached by the more plastic system. The more constrained system covers only 51\% of the distance. In (B) and (C), the vertical positions of the landscapes indicate only the order of plasticity.}
\label{fig:2}
\end{figure}

Along a coupling ray, where the overall scale of cross-coupling changes at fixed self-coupling and fixed normalized coupling architecture, \(\sigma\) changes with \(P\) and the system crosses the critical threshold at \(P = P_{\mathrm{opt}}\). Because \(P_{\mathrm{opt}}\) depends on self-coupling and on the cross-coupling architecture, networks with the same plasticity can lie on opposite sides of the threshold. Conversely, scaling self- and cross-coupling together along a structural ray preserves \(\sigma\) while changing \(P\), so that optimal plasticity can occur at very different absolute levels of plasticity (Fig~\ref{fig:2}). Plasticity and \(\sigma\) therefore carry distinct information, as developed in the third proposition.

The relationship between plasticity and barrier heights also depends on how the constraint changes. Along a structural ray, structural barriers scale exactly inversely with \(P\)~[\hyperlink{ref9}{9}]. Along a coupling ray, by contrast, the relative balance between self-coupling and cross-coupling changes, so barrier heights do not follow the exact inverse scaling with \(P\), although they decrease toward zero as \(\sigma\) approaches 1.

The conventional stability--plasticity trade-off therefore represents a restricted relationship within the plasticity--stability plane (Fig~\ref{fig:1}), itself part of a broader space of change that includes the position relative to criticality. Changes in structural coupling can be compatible with preserved dynamical stability, as illustrated by homeostatic synaptic scaling, where widespread changes in synaptic strength can coexist with stable firing regimes~[\hyperlink{ref32}{32},\hyperlink{ref33}{33}]. Likewise, in model ecological communities, stability can be similar whether species interact strongly with few others or weakly with many~[\hyperlink{ref34}{34}].

Plasticity and stability can be varied independently, but they can also covary as shared parameters change. Along a coupling ray under zero contextual bias, varying cross-coupling at fixed self-coupling and damping makes stability fall to zero at \(\sigma = 1\) and rise again on either side, tracing a curve in the plane rather than moving along a single axis. Along this reference transition, plasticity reaches its optimum if and only if dynamical stability becomes marginal \((P = P_{\mathrm{opt}},S = 0)\).

\subsection{Plasticity and \texorpdfstring{$\sigma$}{sigma}: complementary descriptors of configurational constraint}

The third proposition of the present article is that plasticity and the branching value \(\sigma\) provide distinct but complementary information about configurational constraint. Plasticity depends on the total amount of self-coupling and cross-coupling, whereas \(\sigma\) depends on the balance between them and on the organization of cross-coupling. Together, they characterize both the position relative to the critical threshold and the magnitude of configurational constraint. For instance, two systems can both be critical \((\sigma = 1)\) yet differ in their plasticity. At criticality, the curvature along the critical direction vanishes, but nonlinear restoring terms can still cause the landscape to rise away from the reference state. In a purely linear model, the landscape would instead be flat along this direction. When self-coupling and cross-coupling are scaled together by the same factor, with the nonlinear response function held fixed, \(\sigma\) remains unchanged, while lower plasticity corresponds to a steeper rise of the landscape (Fig~\ref{fig:2}B; see Methods).

This complementarity has consequences for how a system meets a contextual demand. Consider critical systems whose landscapes differ only by a common scaling factor and in which the restoring force increases monotonically along the relevant direction. Reaching a given target configuration then requires a contextual input that increases with the total amount of constraint. Equivalently, the same input moves the more constrained system a shorter distance. Two systems that are both critical can therefore differ in their capacity to meet the same contextual demand (Fig~\ref{fig:2}C).

\begin{figure}[!tbp]
\centering
\includegraphics[trim=64 212 132 102,clip,width=0.72\textwidth]{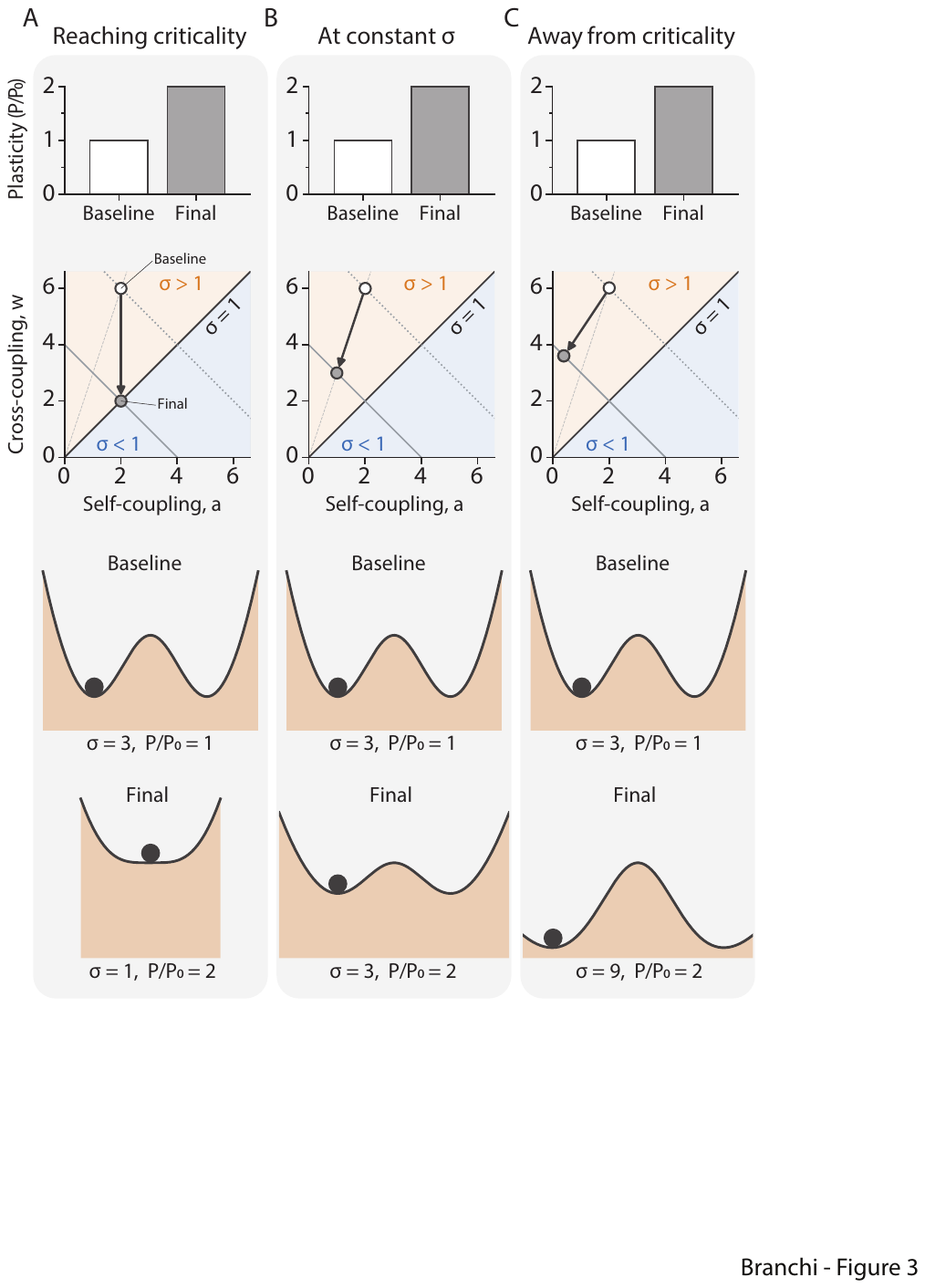}
\caption{\textbf{The same increase in plasticity along three different paths.} In each column plasticity doubles, starting from the same system above threshold, with \(a = 2\) and \(w = 6\) \((\sigma = 3)\), in the two-element network. Rows, from top to bottom: plasticity before and after the change, the path in the plane of Fig~\ref{fig:2}A, and the landscape along the synchronized mode before and after the change, computed from the two-element model (see Methods). All landscapes are drawn on the same scale, without contextual input. In the bar plots and below the landscapes, plasticity is shown relative to its baseline value \((P_{0})\). In the plane, all arrows start from the same point (open circle) and end on the same line of equal plasticity, \(P = 1/4\) (solid grey line). The dotted line is the line of equal plasticity of the starting point, the thin dashed line is its structural ray, and the black diagonal marks the critical threshold. (A) Only cross-coupling decreases, from 6 to 2. \(\sigma\) falls to 1, the barrier vanishes and the curvature at the minimum of the potential vanishes. (B) Self-coupling and cross-coupling are halved along the structural ray. \(\sigma\) is preserved, and the landscape is uniformly rescaled, with barrier and curvature halved. (C) Self-coupling decreases proportionally more than cross-coupling, to \(a = 0.4\) and \(w = 3.6\). \(\sigma\) rises to 9, the alternative states move further apart and the barrier rises despite the increase in plasticity.}
\label{fig:3}
\end{figure}

This distinction bears on influential accounts of the functional benefits of criticality. It has been argued that criticality could provide living systems with an optimal balance between robustness to perturbations and flexibility~[\hyperlink{ref14}{14}]. In a model of resting cortical activity, the network operates just below the threshold at which multiple stable states appear. These states are present only as latent ``ghost'' attractors, which shape ongoing fluctuations and can be stabilized when a task requires it~[\hyperlink{ref35}{35}]. Metastable dynamics have been linked to cognitive flexibility~[\hyperlink{ref36}{36}]. In the case of psychedelics, flattening of the landscape, increased plasticity and tuning closer to criticality have been described together~[\hyperlink{ref37}{37}]. In the present framework, approaching criticality and increasing plasticity are distinct operations. Along a coupling ray, approaching criticality changes the balance between self- and cross-coupling. Along a structural ray, plasticity can increase while \(\sigma\) remains unchanged, without moving the system toward the critical threshold. More generally, the same increase in plasticity can bring a system closer to criticality, leave \(\sigma\) unchanged, or move it further away, depending on how self-coupling and cross-coupling are modified (Fig~\ref{fig:3}). Therefore, neither the value nor the change in plasticity determines \(\sigma\) or how it changes. Systems with the same \(\sigma\), including systems at the critical threshold, may differ substantially in their total amount of configurational constraint and therefore in their capacity for change. Plasticity and \(\sigma\) must therefore be measured separately and treated as distinct but complementary descriptors.

\subsection{The geometric link between plasticity and stability at criticality}

Building on the separate associations of criticality with optimal plasticity~[\hyperlink{ref18}{18}] and with marginal stability~[\hyperlink{ref25}{25},\hyperlink{ref38}{38}], the fourth proposition is that optimal plasticity and marginal stability coincide at criticality by geometric necessity. The simplest geometry in which this can be seen is that of the cusp, adopted here as the reference geometry, the generic form taken by a transition between one and two states when two control parameters vary~[\hyperlink{ref25}{25},\hyperlink{ref39}{39},\hyperlink{ref40}{40}]. The first control parameter, the splitting factor, determines in this geometry whether alternative stable states exist under zero contextual bias. On one side of a threshold the landscape has a single well, and on the other the well splits into two separated by a barrier. The splitting factor varies along the coupling ray. It is set by \(\sigma\), which for a given coupling architecture and self-coupling decreases as plasticity increases, and the threshold lies at \(\sigma = 1\) (see Methods). Plasticity relative to its optimum therefore sets how close the system is to the point where alternative states appear or disappear. With other response functions, alternative states can already exist below threshold, but the reference state still loses stability at \(\sigma = 1\). The second control parameter, the asymmetry factor, pushes the state toward one side or the other. It corresponds to the context in which the system operates, which in the reference model acts on the state without changing the structural coupling. Stability is not a control parameter. It is read off the surface, as the curvature of the occupied well divided by damping. The same geometry has been used for mood, with the strength of a positive feedback deciding whether the response to a stressor is smooth or catastrophic~[\hyperlink{ref41}{41}]. Increasing connectivity enlarges the bifurcation set and the hysteresis of mean-field Ising models~[\hyperlink{ref42}{42}], consistent with the reading of strong connectivity as low plasticity first formalized in~[\hyperlink{ref16}{16},\hyperlink{ref17}{17}].

On this surface, the region with two states is bounded by two fold lines, which meet at a single point, the cusp point. Along each fold line one well merges with the saddle, so that the barrier protecting that state and the curvature holding the system in it vanish together. At the cusp point, reached at \(\sigma = 1\) with zero contextual bias, both wells and the saddle coalesce. The cusp point is the organizing center of the reference bifurcation geometry. The simultaneous vanishing of barrier height and local curvature when a well merges with a saddle is a standard result of bifurcation theory~[\hyperlink{ref25}{25}]. What is proposed here is that optimal plasticity, defined on the structure, and marginal stability, defined on the dynamics, are two readings of this same event along the symmetric reference transition, where the coincidence occurs at \(P = P_{\mathrm{opt}}\). This geometric argument relies on a potential landscape. The coincidence of criticality and marginal stability under zero contextual bias also holds for the non-gradient networks considered in Methods. With mixed-sign coupling, frustration can generate many alternative minima, as in spin glasses~[\hyperlink{ref43}{43}], although alternative equilibria are ruled out if the absolute-weight condition in Methods is satisfied.

This geometric link has a direct consequence. A system that requires rapid exponential recovery around its unbiased equilibrium must operate away from the cusp point (see Intervention: regulating change by modifying plasticity and stability).

\subsection{The same stability on both sides of optimal plasticity}

\begin{figure}[!tbp]
\centering
\includegraphics[trim=58 532 59 114,clip,width=0.94\textwidth]{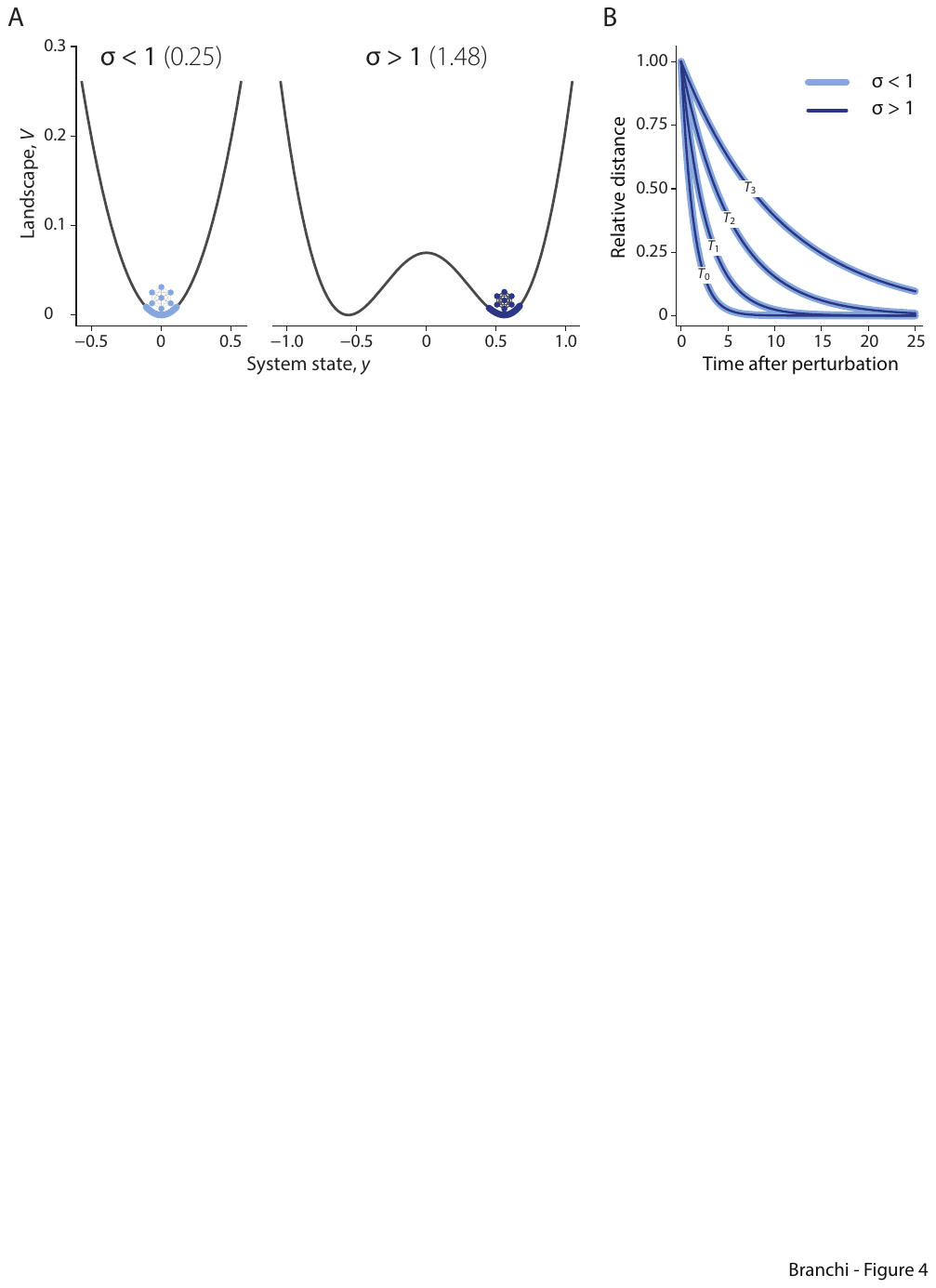}
\caption{\textbf{The same critical slowing down with and without alternative states.} (A) Landscapes of a system below threshold (\(\sigma = 0.25\)), which has a single stable state and is weakly coherent, and of a system above threshold (\(\sigma = 1.48\)), which has two alternative stable states separated by a barrier. Both are computed from the two-element model without contextual input, with the same self-coupling (see Methods), and correspond to stage \(T_{0}\) in (B). They are drawn on the same scale, with the potential set to zero at the occupied minimum. The colored arc marks the bottom of the occupied well, where the two landscapes have the same local curvature, hence, at equal damping, the same stability. Networks of seven elements are drawn as in Fig~\ref{fig:1}, with colors indicating the side of the threshold. (B) Return to the occupied state after a small perturbation, computed for the same model at four successive stages of approach to threshold (\(T_{0}\), \(T_{1}\), \(T_{2}\) and \(T_{3}\)). At each stage the two systems have the same stability, which is halved from one stage to the next. The return slows down progressively, and at each stage the curves of the two systems coincide for equal initial displacements along the synchronized mode in the linearized dynamics. Distance from the occupied state is expressed relative to its value immediately after the perturbation, and time in units of \(\gamma/a\). Above threshold a large perturbation can carry the system over the barrier into the alternative state, whereas below threshold no alternative stable state exists.}
\label{fig:4}
\end{figure}

The fifth proposition of the present article is that the same stability can occur on both sides of the critical threshold corresponding to optimal plasticity. At the symmetric transition between one and two states, stability vanishes at threshold and is positive for the stable states on either side, as is standard in the theory of phase transitions and bifurcations~[\hyperlink{ref25}{25},\hyperlink{ref38}{38},\hyperlink{ref44}{44}]. In the symmetric two-element model, this relation can be written explicitly as \(S = a\,g(\sigma)/\gamma\), where \(g\) vanishes at \(\sigma = 1\) and is positive on both sides (see Methods). For a given coupling architecture and restoring coefficient, \(\sigma\) decreases as \(P\) increases and equals 1 at \(P = P_{\mathrm{opt}}\), so stability falls to zero at optimal plasticity and rises again on either side. Close to threshold, the vanishing of stability at threshold and its positivity on both sides also hold with heterogeneous restoring coefficients and asymmetric non-negative coupling, under the conditions specified in Methods. What the proposition adds is the interpretation of the two sides in terms of plasticity. A given value of stability can correspond to two levels of plasticity, one below and one above the optimum. At equal damping, two systems can therefore recover from small perturbations at the same rate even when only one of them has an alternative stable state (Fig~\ref{fig:4}). Stability alone does not tell on which side of optimal plasticity a system lies.

\subsection{Critical slowing down without alternative states}

The occurrence of the same stability on both sides of optimal plasticity has important consequences for early-warning signals. Critical slowing down, the progressively slower recovery from small perturbations as stability approaches zero, has been used to anticipate transitions in ecosystems, climate, mental health and engineered systems~[\hyperlink{ref41}{41},\hyperlink{ref45}{45--48}]. Under comparable noise and sampling conditions, it is generally accompanied by increases in variance and lag-one autocorrelation. However, previous work has shown that slowing down is not specific to tipping points. It can occur before a catastrophic shift and, in a weaker form, along a smooth response with no bifurcation~[\hyperlink{ref49}{49}]. These indicators therefore do not necessarily imply the existence of alternative stable states or distinguish the type of transition being approached~[\hyperlink{ref49}{49--51}].

The present framework provides a structural interpretation of this non-specificity. Along the symmetric reference transition, comparable stability can occur on opposite sides of optimal plasticity, under different structural conditions. Below the optimum, alternative stable states are separated by barriers. Above it, no alternative stable state exists and internal coherence progressively weakens as coupling decreases. Within the reference cusp geometry, these conditions can give rise to catastrophic and smooth responses to context, respectively. The distinction parallels previous findings in which the strength of positive feedback determines whether responses to stressors are smooth or catastrophic~[\hyperlink{ref41}{41}]. In the present framework, stronger feedback corresponds to stronger coupling and, at fixed self-coupling and architecture, lower plasticity.

Slowing down therefore indicates reduced stability but does not reveal on which side of optimal plasticity a system lies. Distinguishing the two structural regimes requires additional information. The first route is to determine plasticity relative to its optimum from the network, provided that structural self- and cross-coupling can be identified, rather than only the effective coupling around the occupied state. When this is not possible, the response to changes in context provides a second route. Under slowly varying context, the state responds continuously and reversibly above optimal plasticity, whereas below it the state can exhibit jumps and hysteresis when the context crosses the folds~[\hyperlink{ref41}{41},\hyperlink{ref49}{49},\hyperlink{ref52}{52}].

This distinction does not require a potential. Close to threshold, it extends to networks with asymmetric non-negative coupling and heterogeneous restoring coefficients, under the conditions specified in Methods. With mixed-sign coupling, the transition can instead be oscillatory, and the appearance of sustained oscillations can then provide a distinguishing sign. Hysteresis weakens near threshold and requires sufficiently slow contextual variation, while noise and finite observation can complicate its detection.

\subsection{Regimes of the plasticity--stability plane}

The plane provides a conceptual space for distinguishing four idealized corner regimes and a critical one on the lower edge (Fig~\ref{fig:1}). Real systems may shift between them across temporal scales, contexts, and levels of organization. At fixed coupling architecture and self-coupling, in the two regimes with plasticity below its optimum (\(\sigma > 1\)), the system is a coherent object held in its state by barriers, which decrease as the threshold is approached. In the two regimes with plasticity above its optimum (\(\sigma < 1\)), internal coherence progressively weakens as coupling decreases, without the system becoming dynamically unstable. In both cases, dynamical stability can be either high or low. High and low stability are meant here relative to a system with the same plasticity (Fig~\ref{fig:1}).

A first regime is characterized by low plasticity and high dynamical stability (Fig~\ref{fig:1}, top-left). Here the system is rigid and stable. It preserves its current organization, returns rapidly after small perturbations, and has limited access to alternative states.

A second regime is characterized by low plasticity and low dynamical stability (Fig~\ref{fig:1}, bottom-left). The system remains a coherent object held by barriers and, at the same plasticity, the landscape is the same as in the first regime. What differs is the damping, which is stronger. Small perturbations are still reabsorbed, but slowly, and the system lingers away from its state before returning to it.

A third regime combines excess plasticity with high dynamical stability (Fig~\ref{fig:1}, top-right). Above optimal plasticity, the equilibrium is unique and small perturbations decay rapidly. As coupling weakens, the elements become progressively less coordinated, and no alternative collective state is available to be entered.

A fourth regime combines excess plasticity with low dynamical stability (Fig~\ref{fig:1}, bottom-right). As in the third regime, the equilibrium is unique and the elements are weakly coherent and, at the same plasticity, the landscape is the same. Small perturbations still decay, since above optimal plasticity stability remains positive, but they decay slowly, because the damping is stronger. The system is protected neither by barriers nor by a fast return.

Along the symmetric reference transition, optimal plasticity (\(\sigma = 1\)) coincides with marginal dynamical stability (\(S = 0\)), defining the critical point on the lower edge of the plane. At this point, exponential recovery from perturbations along the critical direction is lost. As this threshold is approached from below optimal plasticity, reduced barriers can facilitate transitions between alternative coherent states~[\hyperlink{ref18}{18}]. The distinction between these regimes concerns the system's permissive capacity, whereas contextual input can direct the resulting change.

\section{Discussion}

The framework developed here shows that plasticity, dynamical stability, and position relative to criticality are distinct but interrelated coordinates for characterizing change. Plasticity quantifies the capacity for change as the inverse of configurational constraint~[\hyperlink{ref9}{9}], whereas dynamical stability describes how perturbations of the occupied state evolve over time. Although both depend on the system's structural coefficients, they can be varied independently. Their combinations therefore define a plasticity--stability plane in which systems with the same plasticity can differ in stability, and systems with the same stability can differ in plasticity. Within this framework, the stability--plasticity dilemma arises along particular paths through this plane.

Plasticity and criticality provide complementary, rather than interchangeable, information. Plasticity depends on the total amount of self-coupling and cross-coupling, whereas the branching value \(\sigma\), which indexes the position of the system relative to criticality, depends on their balance and on the organization of cross-coupling. Systems with the same plasticity can therefore occupy different positions relative to the critical threshold, while systems with the same \(\sigma\), including systems at criticality, can differ in plasticity (Fig~\ref{fig:2}). Even at criticality, where the curvature along the critical direction vanishes, plasticity can affect the response to contextual input. Along a structural ray, \(\sigma\) and the normalized coupling architecture remain unchanged, whereas plasticity determines the absolute scale of the landscape, provided that the nonlinear response function is held fixed. When \(\sigma > 1\), plasticity sets the absolute height of the barriers between alternative states. When \(\sigma < 1\), in the linearized dynamics at fixed damping and noise intensity, differences between elements fluctuate more widely as plasticity increases, while their correlations remain unchanged.

In several existing models, coupling is characterized by relative measures, fixed reference scales, or parameters external to the structure, rather than by its aggregate magnitude as a distinct structural coordinate. In models of opinion dynamics, susceptibility to the opinions of others is weighed against anchoring to initial opinions, with influence weights normalized for each individual~[\hyperlink{ref53}{53}]. In network models of attitudes, the overall strength of thresholds and weights is set by attention, acting as an inverse temperature, rather than by the structure of the network~[\hyperlink{ref54}{54}]. In model ecological communities, self-regulation is fixed and stability depends on interaction strength relative to it~[\hyperlink{ref34}{34}], and in neuronal avalanches the branching ratio indexes the relative balance of propagation~[\hyperlink{ref10}{10}].

Although distinct, the three coordinates are related. At the symmetric transition under zero contextual bias, optimal plasticity, criticality, and marginal stability coincide (\(P = P_{\mathrm{opt}}\), \(\sigma = 1\), \(S = 0\)). At this point, exponential recovery along the critical direction is lost, which makes criticality unsuitable where rapid exponential recovery is required.

\begin{figure}[!tbp]
\centering
\includegraphics[trim=76 321 107 80,clip,width=0.86\textwidth]{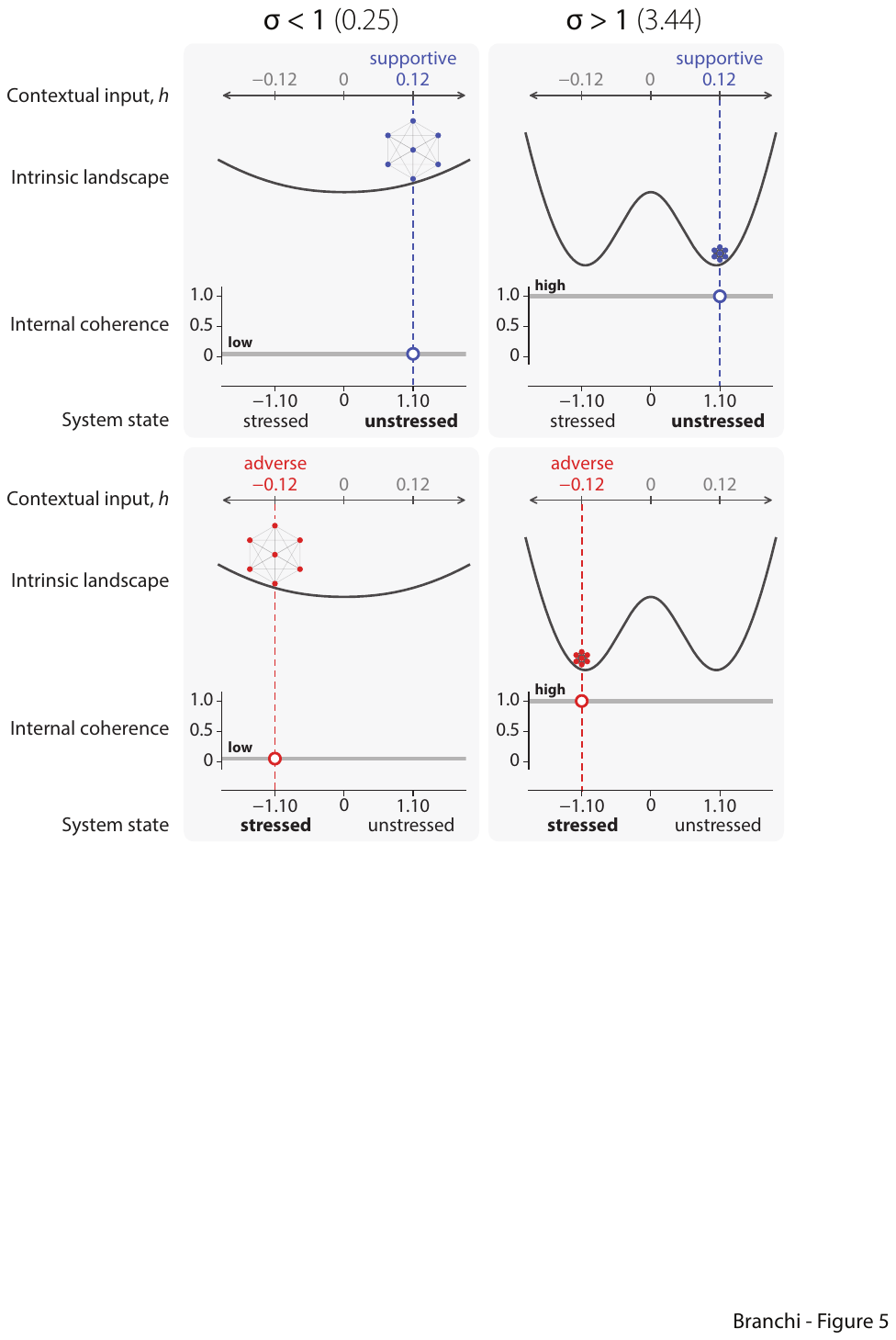}
\caption{\textbf{The same contextual input and average system state with different internal coherence.} A system below threshold (left, \(\sigma = 0.25\)) and a system above threshold (right, \(\sigma = 3.44\)), computed from the two-element model (see Methods), each exposed to a supportive context (upper panels, blue, \(h = 0.12\)) and to an adverse one (lower panels, red, \(h = -0.12\)). Within each panel, from top to bottom, are shown the contextual input, the intrinsic landscape with the position of the system under that input, the baseline internal coherence, and the system state. The curves are the intrinsic landscapes, drawn without the context to distinguish the capacity to change, which is internal to the system, from the contextual input, which gives change its force and direction. The position of the elements indicates the response to that input. Below threshold, the intrinsic landscape has a single stable state, and the system shifts with the context. Above threshold, it has two alternative stable states, and the system is shown near the one favored by the context. The disfavored well remains locally stable under these inputs, so that a system already occupying it can remain there. In the case shown, the two systems reach the same average state under the same context, exemplified here as stressed or unstressed. The two systems differ in both \(\sigma\) and self-coupling (\(a = 0.116\) and \(a = 1\)), because with equal self-coupling the same input would not lead them to the same state. The outcome is given by this state together with baseline internal coherence, whose level is marked by the grey line. Coherence is the correlation between the elements of the corresponding seven-element network at baseline, that is, without contextual input (see Methods). It is higher above threshold (1) than below threshold (0.05). Networks are drawn as in Fig~\ref{fig:1}, with distances between elements computed under the input. At equal noise intensity, the standard deviation of differences between elements is about 4.5 times larger below threshold than above it. Whether lower coherence impairs functioning depends on the functional demands of the system and is not established by the model.}
\label{fig:5}
\end{figure}

The distinction between plasticity and dynamical stability also has consequences for interpreting dynamical observations. Systems on opposite sides of optimal plasticity can exhibit the same stability and similar signatures of critical slowing down, despite occupying different structural regimes. In the models considered here, below the optimum alternative collective states are separated by barriers, whereas above it alternative states are absent and internal coherence progressively weakens as coupling decreases (Fig~\ref{fig:4}). Stability alone therefore does not reveal which alternatives are available to the system or how coherently its elements operate. In empirical applications, slowing down should be complemented by other evidence consistent with alternative states, such as bimodality or hysteresis under slowly varying conditions, before a transition between alternative stable states is inferred~[\hyperlink{ref52}{52}]. These structural differences may also have functional implications. Systems can reach the same average state while differing in baseline internal coherence (Fig~\ref{fig:5}). Where coherence contributes to function, the same average state may be associated with different outcomes.

\subsection{Intervention: regulating change by modifying plasticity and stability}

Intervention requires consideration of two complementary and equally essential levels of analysis~[\hyperlink{ref4}{4}]. The first concerns what the system is required to do, as specified by contextual demands that provide the instructive component of causality~[\hyperlink{ref55}{55}]. This component, often overlooked, is essential for understanding the behavior of complex systems. The second is whether the system is capable of changing to match contextual demands, which reflects permissive capacity and depends on the system's plasticity, dynamical stability, and position relative to criticality. An intervention acting on permissive capacity becomes relevant when the system is unable to operate within the regime demanded by the context.

\subsubsection{Instructive causality comes from context and self-organization}

Context is not a background against which the system operates. In the framework of the Context Theory of Constrained Systems~[\hyperlink{ref55}{55}], the emergent outcome of a complex system, unlike that of a non-complex system, is not determined by direct causal relationships between specific elements and the outcome. Elements inside the system act on this emergent outcome only permissively, shaping the space of possible outcomes, whereas factors outside the system can act instructively, driving it toward a specific outcome~[\hyperlink{ref4}{4}]. Instruction can also arise through self-organization of the whole system, as in self-organized criticality, in which a system drives itself toward its critical point~[\hyperlink{ref26}{26}]. In this case too, individual elements play only a permissive role. In the symmetric model, the structural parameters leave the two directions of change equivalent, and contextual input breaks this symmetry. Changes in plasticity, dynamical stability or position relative to criticality therefore have limited predictive value for the direction or functional value of subsequent change unless the contextual demands and the processes directing change are specified.

\subsubsection{Meeting the contextual demand}

The same contextual demand can be met in different ways. A system whose plasticity is below its optimum and one whose plasticity is sufficiently above it can both align with that demand and reach the same average state. At baseline, the first is a coherent object, the second a collection of weakly coherent elements. In the latter, differences between elements also fluctuate more widely around the state reached (Fig~\ref{fig:5}). Differences in the total amount of constraint can also affect the capacity to meet a contextual demand, even when both systems operate at criticality (Fig~\ref{fig:2}B, C). Plasticity may also be associated with the time required for realized change. Empirically, higher baseline network-based plasticity has been associated with shorter times to clinical recovery, particularly under favorable contextual conditions~[\hyperlink{ref21}{21}].

Dynamical stability adds a distinct temporal dimension. In the reference gradient model, increasing damping at a fixed constraint landscape reduces stability without changing plasticity or the equilibrium reached under a sustained contextual input. It slows the approach to that equilibrium and, provided the response remains within the same basin of attraction, the return after the input is removed. Thus, systems with the same structural capacity for change can reach the same state under the same contextual demand while differing in how rapidly they reach or relinquish it. Whether rapid recovery or greater persistence of a response is preferable depends on the functional demands of the context.

The overall outcome can therefore depend not only on the alignment of the system with its context, but also on its coherence and the temporal dynamics of reaching and relinquishing the demanded state. The same average state can thus correspond to different outcomes.

\subsubsection{Selecting the operating regime}

The geometric link at criticality places a relevant restriction on the choice of operating regime in the plasticity--stability plane. Along the symmetric reference transition under zero contextual bias, optimal plasticity entails marginal stability, so that whether this regime is appropriate depends on the need for rapid exponential recovery. Deep artificial neural networks provide an analogue of a setting in which marginal propagation can be functionally advantageous. At the boundary between the ordered and chaotic phases, small perturbations neither contract nor expand under layer-to-layer propagation, whereas they contract in the ordered phase and expand in the chaotic phase~[\hyperlink{ref56}{56}]. This allows information to propagate through many layers without rapidly fading or becoming excessively amplified, and the ability to train very deep networks has been associated with initialization near this boundary~[\hyperlink{ref57}{57}]. Whether this regime corresponds to optimal plasticity as defined here remains to be established.

In physiological systems such as the brain or the heart, by contrast, functionally appropriate states must often be entered when required and relinquished when the eliciting condition ends. In the brain, prolonged activation of stress-responsive systems after a stressor has passed can be detrimental~[\hyperlink{ref58}{58}]. Likewise, heart-rate control must accommodate changing physiological demands while maintaining robust homeostasis and organized cardiovascular function in response to internal and external disturbances~[\hyperlink{ref59}{59}]. In modes that require rapid exponential recovery, sustained operation at criticality, and thus at optimal plasticity along the symmetric reference transition, is therefore precluded. Criticality may nevertheless be reached transiently or in subsystems with different functional demands.

A second restriction arises because the value of optimal plasticity is specific to each system (Fig~\ref{fig:2}). Along a coupling ray, at fixed self-coupling and coupling architecture, maintaining criticality requires plasticity to remain at this system-specific optimum, which may correspond to either a low or a high level of plasticity. In either case, deviations from the optimum have different consequences on its two sides. Increasing plasticity beyond it progressively weakens internal coherence, whereas reducing plasticity below it introduces barriers between alternative collective states.

Cardiac electrical coordination provides a possible physiological illustration of the importance of preserving internal coherence. Experimental reductions in intercellular coupling can impair coordinated electrical propagation and increase susceptibility to arrhythmias~[\hyperlink{ref60}{60}]. Although optimal plasticity has not been established for cardiac tissue within the present framework, this example illustrates how functional requirements can constrain the weakening of coupling and, consequently, increases in plasticity obtained through it.

\subsubsection{Targeting plasticity and dynamical stability}

Interventions can target plasticity, dynamical stability, or both. Changing cross-coupling at fixed self-coupling modifies barrier heights above threshold~[\hyperlink{ref9}{9}], internal coherence below threshold (Fig~\ref{fig:1}), and can also affect dynamical stability (Fig~\ref{fig:4}). Changing self-coupling at fixed cross-coupling can modify both plasticity and \(\sigma\) and shift the system-specific value of optimal plasticity, consistent with the classical relationship between interaction strength and intrinsic restoring coefficients~[\hyperlink{ref34}{34}]. Scaling self- and cross-coupling together changes plasticity at fixed \(\sigma\), and can thereby alter the reach of change under a given contextual demand without moving the system relative to the critical threshold (Fig~\ref{fig:2}). At fixed damping, this scaling also changes dynamical stability at a non-marginal unbiased equilibrium, while stability remains zero at the critical threshold. Dynamical stability can instead be modified at constant plasticity by redistributing constraint between self-coupling and cross-coupling, although this can change the system's position relative to criticality. Changing damping provides a way to modify dynamical stability without altering plasticity or position relative to criticality. Because the same stability can occur on both sides of optimal plasticity, stability alone does not identify the structural regime in which an intervention operates (Fig~\ref{fig:4}).

The consequences of a change in plasticity also depend on how it is produced. The same increase in plasticity can bring a system toward criticality, preserve its position relative to criticality, or move it further away, depending on the changes in self-coupling and cross-coupling (Fig~\ref{fig:3}). This is relevant when internal coherence must be preserved, as in the cardiac example above. Increases in plasticity obtained by reducing self-coupling need not weaken internal coherence, because they can move the system toward criticality from below threshold or further away from criticality within the regime supporting alternative collective states (Fig~\ref{fig:3}C).

Criticality can support reconfiguration while preserving internal coherence, but even at criticality, the reach of this reconfiguration can depend on the total amount of constraint (Fig~\ref{fig:2}B, C). Criticality therefore does not represent a universal maximum of adaptability or a universally preferable operating point. The appropriate operating regime must be selected in terms of plasticity, dynamical stability, and position relative to criticality, considering the structural changes through which plasticity is modified, the changes required by the context, their temporal demands, and the need to preserve internal coherence.

\subsection{Conclusions}

The permissive capacity of a system, its capacity to respond to contextual input, cannot be fully characterized by a single quantity~[\hyperlink{ref4}{4},\hyperlink{ref61}{61}]. Plasticity indicates how strongly the system's configuration is constrained, dynamical stability how rapidly it recovers from small perturbations, and position relative to criticality how close it is to the threshold for alternative collective states, and on which side. These properties are distinct, and none of them alone, criticality included, determines whether a system can meet a given contextual demand. These three coordinates need not be exhaustive, and other system properties may also contribute to permissive capacity. They nevertheless provide a basis for designing interventions aimed at facilitating desired changes or preventing unwanted ones, rather than simply increasing or decreasing plasticity or stability.

\section{Methods}

\subsection{No alternative states when \texorpdfstring{$\sigma$}{sigma} is below 1}

\textbf{Setup and result.} Consider \(N\) monostable elements, each with a single rest state to which it returns, when uncoupled, under a common intrinsic restoring coefficient \(a > 0\). The state \(x_{i}\) of element \(i\), measured from its rest state, follows \(\gamma\,dx_{i}/dt = -ax_{i} + \sum_{j}w_{ij}f(x_{j})\), where \(\gamma > 0\) is a uniform damping coefficient, \(w_{ij} \geq 0\) is the weight of the coupling from element \(j\) to element \(i\) (with \(w_{ii} = 0\)), and \(f\) is a saturating response, a function that increases and levels off, with \(f(0) = 0\), \(f'(0) = 1\) and slope \(0 < f' \leq 1\). Let \(\lambda_{\max}(W)\) be the largest real part of the eigenvalues of the coupling matrix \(W\), and \(\sigma = \lambda_{\max}(W)/a\) the branching value. A standard comparison argument shows that, if \(\sigma < 1\), the origin, where all elements are at rest, is the unique equilibrium and attracts every trajectory.

\textbf{Argument.} Since \(f(0) = 0\) and its slope never exceeds 1, \(|f(x)| \leq |x|\). Because \(w_{ij} \geq 0\), the distance of each element from rest therefore obeys
\[\gamma\,d|x_{i}|/dt \leq -a|x_{i}| + \sum_{j}w_{ij}|x_{j}|,\]
so the vector of these distances is bounded by the solution of the linear system with matrix \(( -aI + W)/\gamma\), where \(I\) is the identity matrix. Every eigenvalue of this matrix has negative real part when \(\lambda_{\max}(W) < a\), so every trajectory converges to the origin. This establishes global asymptotic stability of the origin. The gradient model below, which derives from a potential when coupling is symmetric, has the same linearization at rest and satisfies the same comparison bound, although its nonlinear coupling term also depends on the state of the receiving element. Applied to the difference between two trajectories of the dynamics defined above, the same argument also establishes exponential contraction in a suitable weighted norm~[\hyperlink{ref62}{62}].

\textbf{Consequences.} Within this class of networks, below threshold there is no alternative equilibrium and hence no barrier separating alternative equilibria. The constraint can still act on the coherence of fluctuations, the degree to which the elements move together, as illustrated by the two-element model below. For two elements with symmetric coupling \(w\), so that \(\sigma = w/a\), and independent white noise of equal intensity, the correlation between their fluctuations in the linearized dynamics equals \(\sigma\). In this case \(P = 1/(a + w)\), with each matrix entry counted once (see below), so that at fixed \(a\) coherence decreases as plasticity increases. More generally, for symmetric non-negative coupling below threshold, linearized dynamics and independent white noise of equal intensity, the stationary covariance matrix \(\Sigma\) is proportional to \((aI - W)^{-1}\). Since \((aI - W)\Sigma\) is proportional to the identity matrix, the transmission gain \(K_{ij}\), the equilibrium displacement of element \(i\) when element \(j\) is held displaced by one unit, equals \(\Sigma_{ij}/\Sigma_{jj}\). The correlation between their fluctuations is therefore \(\rho_{ij} = \sqrt{K_{ij}K_{ji}}\). Because every positive transmission gain decreases as cross-coupling weakens along a coupling ray~[\hyperlink{ref30}{30}], all positive pairwise correlations decrease as plasticity increases at fixed self-coupling. The result also holds for the absolute correlations in structurally balanced signed networks, for which a change of sign of selected variables makes all couplings non-negative while leaving the spectrum and the noise covariance unchanged. In frustrated networks, this monotonic decrease is not guaranteed. Near the origin, \(S = (a - \lambda_{\max}(W))/\gamma = a(1 - \sigma)/\gamma\), which is positive below threshold and vanishes as \(\sigma\) approaches 1. The uniqueness result extends to coupling of mixed sign and to heterogeneous restoring coefficients \(a_{i}\) under the stronger condition that every eigenvalue of \(- \operatorname{diag}(a_{i}) + |W|\) has negative real part, where \(|W|\) is the matrix of absolute weights. For signed coupling, this absolute-weight condition is sufficient but not necessary. Its failure does not imply either a loss of local stability or the existence of alternative equilibria.

\subsection{Plasticity, stability, and \texorpdfstring{$\sigma$}{sigma} as distinct coordinates}

\textbf{Setup and result.} Consider a network of \(N\) elements at its reference rest state, and let \(x\) collect the small deviations from it. There, with response slopes normalized to one, the linearized dynamics \(dx/dt = Jx\) decompose as \(J = (A + W)/\gamma\), where \(A = -\operatorname{diag}(a_{1},\ldots,a_{N})\) collects the intrinsic restoring coefficients, \(W\), with zero diagonal, the coupling between elements, and \(\gamma > 0\) is a uniform damping coefficient. Plasticity and stability are
\[P(A,W) = N/(\sum_{i}|a_{i}| + \sum_{i \neq j}|w_{ij}|), \qquad S = -\alpha(J),\]
where \(\alpha(J)\), the spectral abscissa, is the largest real part of the eigenvalues of \(J\) and determines the asymptotic rate of growth or decay of perturbations. Every matrix entry is counted once~[\hyperlink{ref9}{9}]. \(P\) depends only on the total magnitude of the structural coefficients, whereas \(S\) depends also on their organization and on damping. With a common restoring coefficient, \(A = -aI\), \(P = 1/(a + \bar{w})\), where \(\bar{w} = (1/N)\sum_{i \neq j}|w_{ij}|\), and \(S = -\alpha(A + W)/\gamma\). In the two-element model below, the intrinsic restoring coefficient is the diagonal entry of the Hessian at the reference state. At other equilibria the Jacobian also contains the response slopes, whereas \(P\) is evaluated here on the structural coefficients at baseline, before the transition of interest. The constructions below assume that the coupling contributions can be jointly realized. Two results follow.

\begin{enumerate}
\def\labelenumi{\arabic{enumi}.}
\item
  Plasticity and stability do not determine each other. Neither is a single-valued function of the other.
\item
  Plasticity does not determine \(\sigma\). Networks with the same plasticity can lie on opposite sides of the critical threshold, and networks at the threshold can differ in plasticity.
\end{enumerate}

\textbf{Argument for result 1.}

\emph{Construction 1, stability changes at fixed plasticity.} With \(A = -aI\) and non-negative coupling \(({\bar{w}}_{0} > 0)\), weight is shifted from self-coupling to coupling, \(a(t) = a_{0} - t\) and \(W(t) = (1 + t/{\bar{w}}_{0})W_{0}\), with \(0 < t < a_{0}\). The sum \(a + \bar{w}\), hence \(P\), and damping are unchanged, whereas \(S(t) = S_{0} - t[ 1 + \lambda_{\max}(W_{0})/{\bar{w}}_{0}]/\gamma\).

\emph{Construction 2, plasticity changes at fixed stability.} Scaling \(A\), \(W\) and \(\gamma\) by a common factor \(1 + t > 0\) leaves \(J\), hence \(S\) and \(\sigma\), unchanged, while \(P(t) = P_{0}/(1 + t)\). Damping is not required. With two elements and symmetric non-negative coupling, \(0 \leq w < a\), \(S = (a - w)/\gamma\) and \(P = 1/(a + w)\), so increasing \(a\) and \(w\) by the same amount \(t > 0\) at fixed damping leaves \(S\) unchanged and lowers \(P\), while \(\sigma = w/a\) approaches 1.

\emph{Construction 3, stability changes at fixed landscape.} Where the dynamics admit a potential, scaling damping, \(\gamma(t) = (1 + t)\gamma_{0}\) with \(t > -1\), leaves \(A\), \(W\), \(P\), \(\sigma\) and every barrier unchanged, while \(S(t) = S_{0}/(1 + t)\).

Constructions 1 and 3 rule out \(S\) as a single-valued function of \(P\), and construction 2 rules out the converse.

\textbf{Argument for result 2.} With \(A = -aI\), \(\sigma = \lambda_{\max}(W)/a\) (see above). \(\sigma\) therefore depends on the ratio between coupling and self-coupling and on the organization of coupling, not on their sum.

\emph{Coupling ray.} With \(W(t) = (1 + t)W_{0}\) at fixed \(a\) and \(t > -1\), \(\sigma(t) = (1 + t)\sigma_{0}\) and \(P(t) = 1/[ a + (1 + t){\bar{w}}_{0}]\). When \(\lambda_{\max}(W_{0}) > 0\), \(\sigma\) increases as \(P\) decreases and reaches 1 at the optimal plasticity \(P_{\mathrm{opt}} = 1/[ a(1 + r)]\), with \(r = \bar{w}/\lambda_{\max}(W)\) set by the architecture, so that \(P/P_{\mathrm{opt}} = (1 + r)/(1 + r\sigma)\), or \(2/(1 + \sigma)\) for two symmetrically coupled elements. Along such a ray \(\sigma\) is determined by \(P\), but no universal relation between \(\sigma\) and \(P\) exists.

\emph{Structural ray.} Scaling \(A\) and \(W\) together fixes \(\sigma\) while \(P\) scales inversely, so networks at the threshold can have any absolute plasticity.

\emph{Redistribution.} For symmetric non-negative coupling, redistributing the weights at fixed \(a\) and fixed \(\sum|w_{ij}|\) leaves \(P\) unchanged, whereas \(\lambda_{\max}(W)\) ranges from \(\bar{w}\), when every element receives the same total coupling, to \(N\bar{w}/2\), when all weight is concentrated on a single pair of elements. The lower bound follows from the Rayleigh quotient of the uniform vector, and the upper bound from \(2x_{i}x_{j} \leq 1\) for any unit vector \(x\). At fixed plasticity and self-coupling, \(\sigma\) therefore ranges from \(\bar{w}/a\) to \(N\bar{w}/(2a)\), and \(P_{\mathrm{opt}}\) varies accordingly. For \(N > 2\) and \(\bar{w} < a < N\bar{w}/2\), redistribution alone can move a network across the critical threshold without any change in \(P\).

\textbf{Consequences.} Where intrinsic dynamics, damping and coupling can be modified separately, \(P\) and \(S\) are locally independently parameterizable. This concerns parameter variation, not statistical independence in natural populations. Along a coupling ray at fixed intrinsic terms and damping the two change together (see below), and the combinations realizable within a model family need not cover the whole plane. No one-dimensional trade-off is therefore entailed by coupled-network dynamics. Neither \(P\) nor \(\sigma\) can be inferred from the other alone. Stability and \(\sigma\) are related within restricted model families but remain distinct, because damping changes \(S\) without changing \(\sigma\), and the same \(S\) occurs on both sides of the threshold (see below). Even at fixed damping, two systems can have the same plasticity and local stability yet lie on opposite sides of the critical threshold. In the two-element model below with \(\gamma = 1\), the systems with \(a = 1.2\), \(w = 0.8\) and with \(a = 0.884\), \(w = 1.116\) both have \(P = 0.5\) and \(S = 0.4\) in the occupied state, with the second pair of coefficients rounded to three decimal places, but the first has one stable state and the second two.

\subsection{Optimal plasticity, marginal stability and criticality converge: curvature vanishes but constraint remains}

\textbf{Setup and result.} In a gradient system, \(\gamma\,dx/dt = -\nabla V(x)\), with \(\gamma > 0\), the occupied state is a minimum of the potential \(V\). Its stability is \(S = \kappa/\gamma\), where \(\kappa\) is the smallest eigenvalue of the Hessian. When an alternative minimum exists, \(\Delta V\) is the lowest separating barrier under zero contextual bias. The coefficients \(a\) and \(w\) shape the landscape, whereas damping is not part of it. \(P\) and \(\sigma\) are evaluated at baseline. Three results follow.

\begin{enumerate}
\def\labelenumi{\arabic{enumi}.}
\item
  Barriers and curvature are consequences of plasticity, not its definition. Along a structural ray they scale inversely with \(P\), whereas outside it the same \(P\) can correspond to different barriers.
\item
  Along the symmetric transition under zero contextual bias, barriers and curvature vanish together at \(\sigma = 1\), so that optimal plasticity and marginal stability are two readings of one geometric event.
\item
  At \(\sigma = 1\) the configurational constraint remains, and the reach of change under contextual input still depends on it.
\end{enumerate}

\textbf{Two-element model.} Two elements with restoring coefficient \(a\) and symmetric coupling \(w > 0\) have the potential \(V = \tfrac{1}{2}a(x_{1}^{2} + x_{2}^{2}) - w\tanh x_{1}\tanh x_{2} - h(x_{1} + x_{2})\). The input \(h\) represents the context. It adds a linear term to \(V\), which favors configurations on one side, without changing the curvature at any fixed configuration (see below). It can nevertheless shift the occupied minimum and change the escape costs of the wells. At the origin the Hessian has diagonal \(a\) and off-diagonal \(-w\), and the sum of the absolute values of its entries, \(2a + 2w\), is the denominator of \(P\). Thus \(P = 1/(a + w)\), \(\sigma = w/a\), \(P_{\mathrm{opt}} = 1/(2a)\) and \(P/P_{\mathrm{opt}} = 2/(1 + \sigma)\). Along the synchronized mode \(x_{1} = x_{2} = y\),
\[V(y) = ay^{2} - w\tanh^{2}y - 2hy \approx (a - w)y^{2} + (2w/3)y^{4} - 2hy.\]

Near threshold this reduces to the cusp normal form~[\hyperlink{ref25}{25},\hyperlink{ref39}{39}],
\[U(y) = y^{4}/4 - \mu y^{2}/2 - \tilde{h}y,\]
where, in \(U\) and in the normal form used below, \(y\) denotes the rescaled coordinate \(\sqrt{b}y\), with \(b = 4w/3\), whereas in \(V\) it retains its original meaning. Then \(\mu = w - a = a(\sigma - 1)\) is the splitting factor and \(\tilde{h} = \sqrt{b}h\), the rescaled contextual input, is the asymmetry factor. Because the synchronized direction has length \(\sqrt{2}\), the dynamics along it read \(\gamma\,dy/dt = -U'(y)\).

\textbf{Argument for result 1.} Scaling \(a\) and \(w\) by \(c > 0\) along a structural ray multiplies the potential under zero contextual bias by \(c\). Barriers, curvature and, at fixed damping, stability therefore scale as \(c\), while \(P\) scales as \(1/c\) and \(\sigma\) is unchanged. Outside a structural ray, redistributing the same constraint changes barriers at fixed \(P\) (see above). Changing damping alters stability without changing the landscape.

\textbf{Argument for result 2.} In the normal form under zero contextual bias, \(\mu < 0\) gives a single well with curvature \(-\mu\). For \(\mu > 0\), two wells at \(y = \pm \sqrt{\mu}\) have curvature \(2\mu\) and are separated by a barrier \(\mu^{2}/4\). At \(\mu = 0\), that is at \(\sigma = 1\), the wells and the saddle coalesce, the barrier vanishing quadratically and the curvature linearly. In the two-element model, \(S = a\,g(\sigma)/\gamma\), with \(g(\sigma) = 1 - \sigma\) below threshold and \(g(\sigma) \approx 2(\sigma - 1)\) close to it above. Stability is therefore positive on both sides and vanishes at optimal plasticity.

\textbf{Argument for result 3.} For critical landscapes \(V_{c}(y) = cV_{1}(y)\) along the critical structural ray, a sustained contextual input \(h\) gives the equilibrium condition \(cV_{1}'(y^{*}) = 2h\). Where \(V_{1}'\) is increasing, more constraint produces a smaller displacement under the same input and requires a larger input to reach the same target. In the two-element model at threshold, \(w = a\), \(P = 1/(2a)\) and \(V(y) \approx (2a/3)y^{4}\). The linear restoring constraint vanishes along the critical direction, but the nonlinear constraint remains and scales inversely with \(P\).

\textbf{Consequences.} Optimal plasticity and marginal stability coincide along the symmetric unbiased transition, but marginal stability can also occur at a context-induced fold with \(\sigma > 1\) (see below). Criticality removes the linear restoring curvature along the critical direction, while curvature can remain positive in other directions and nonlinear constraint persists along the critical direction. Equally critical systems can therefore differ in their response to the same context (Fig~\ref{fig:2}B, C). The comparison assumes equal noise intensity. With additive white noise, scaling the unbiased potential by \(c\) is equivalent, up to a rescaling of time, to dividing the noise intensity by \(c\), so that constraint acts relative to noise.

\subsection{Slowing down does not reveal whether alternative states exist, but hysteresis can}

\textbf{Setup and result.} Consider the cusp of the two-element model above, \(U(y) = y^{4}/4 - \mu y^{2}/2 - \tilde{h}y\), with dynamics \(\gamma\,dy/dt = -dU/dy\). Its equilibria satisfy \(\tilde{h} = y^{3} - \mu y\), with stability \(S = (3y^{2} - \mu)/\gamma\). Near threshold, three results follow.

\begin{enumerate}
\def\labelenumi{\arabic{enumi}.}
\item
  Stability alone does not identify the side of the threshold.
\item
  Under a slowly varying context, the response is reversible for \(\sigma < 1\) and hysteretic for \(\sigma > 1\) when both folds are crossed.
\item
  Close to threshold, the stability pattern of result 1 and the hysteresis distinction of result 2 extend to networks without a potential, including networks with asymmetric coupling. In oscillatory transitions, sustained oscillations can distinguish the two sides instead.
\end{enumerate}

\textbf{Argument for result 1.} Under zero contextual bias, below threshold, where \(\mu < 0\), stability is \(S = -\mu/\gamma\). Above threshold, where \(\mu > 0\), it is \(S = 2\mu/\gamma\). The same small positive stability therefore occurs on both sides, and so do the variance and the lag-1 autocorrelation of small fluctuations, given equal effective noise intensity and sampling interval.

\textbf{Argument for result 2.} Below threshold, \(d\tilde{h}/dy = 3y^{2} - \mu > 0\), so each contextual input has a single equilibrium and the response to a slowly varying context is reversible. Above threshold, two folds, at which a well merges with the saddle, delimit a range of context of width \(4\mu^{3/2}/(3\sqrt{3})\) in which two states coexist. When the context crosses both folds, the state switches between wells and follows different paths as the input increases and decreases.

\textbf{Argument for result 3.} For the network dynamics above, extended to heterogeneous restoring coefficients and a contextual input, \(\gamma\,dx_{i}/dt = -a_{i}x_{i} + \sum_{j}w_{ij}f(x_{j}) + h\), non-negative irreducible coupling gives a real, simple leading eigenvalue with positive eigenvectors, by the Perron--Frobenius theorem. Near threshold, reduction to the center manifold yields a single critical collective mode~[\hyperlink{ref25}{25}]. With an odd response whose leading cubic coefficient is negative, as for tanh, the resulting supercritical pitchfork unfolds into the cusp under contextual bias. The reduced dynamics therefore exhibits the same near-threshold stability pattern and reversible or hysteretic responses, whether or not coupling is symmetric and restoring coefficients are equal. With mixed-sign coupling, a Hopf bifurcation can occur instead. If it produces stable sustained oscillations, oscillatory activity can distinguish the two sides. Mixed-sign coupling can also produce many alternative minima through frustration, as in spin glasses~[\hyperlink{ref43}{43}].

\textbf{Consequences.} Critical slowing down does not establish whether alternative states exist. Rising slowing-down indicators therefore do not necessarily announce an abrupt transition, because the same rise occurs when a system approaches threshold from the side without alternative states, where the response to context remains gradual. Because result 3 does not require a potential, this limit of the indicators is not an artifact of gradient models. Above threshold, large perturbations can also induce transitions between alternative states. Near threshold, the range of context in which two states coexist is narrow, shrinking as \((\sigma - 1)^{3/2}\). Detecting hysteresis there therefore requires the context to vary slowly.

\subsection{Plasticity permits change, context directs it}

\textbf{Setup and result.} The distinction between permissive and instructive causality~[\hyperlink{ref4}{4}] can be illustrated with the cusp of the two-element model above. The intrinsic landscape is \(U_{0}(y) = y^{4}/4 - \mu y^{2}/2\), where \(\mu\) has the sign of \(\sigma - 1\). Along a coupling ray, \(\sigma\) decreases as \(P\) increases and equals 1 at \(P = P_{\mathrm{opt}}\), so \(\mu = 0\) corresponds to optimal plasticity. Context enters as the rescaled contextual input \(\tilde{h}\) above, so that the effective potential is \(U(y) = U_{0}(y) - \tilde{h}y\), with dynamics
\[\gamma\,dy/dt = \mu y - y^{3} + \tilde{h}.\]

Coupling, restoring coefficients and damping are held fixed, so that only the contextual input varies. Three results follow.

\begin{enumerate}
\def\labelenumi{\arabic{enumi}.}
\item
  Plasticity, \(\sigma\) and damping act permissively. \(\sigma\) determines whether alternative states exist under zero contextual bias, plasticity contributes to their barriers, and damping sets the rate of response. None favors one configuration over its mirror image.
\item
  Context acts instructively. It favors configurations on one side and changes the escape costs of the wells, while the intrinsic landscape and its barriers remain unchanged.
\item
  Context can bring a state to marginal stability while \(\sigma > 1\). Marginal stability therefore indicates optimal plasticity only along the symmetric transition under zero contextual bias.
\end{enumerate}

\textbf{Argument for result 1.} Under zero contextual bias, \(U_{0}\) is symmetric, \(U_{0}(y) = U_{0}( -y)\). The splitting factor \(\mu\) decides whether one well or two exist and, when two exist, the barrier between them. Damping sets how fast the state moves. Neither distinguishes \(y\) from \(-y\).

\textbf{Argument for result 2.} For any \(y > 0\), \(U(y) - U( -y) = -2\tilde{h}y\). A positive input therefore favors the positive configuration, and a negative input its mirror image. \(U_{0}\) and its barriers are unchanged, because context does not modify the structural coefficients. While two wells coexist, increasing the input toward one well lowers the escape cost of the other well and raises that of the favored one. These escape costs and the initial state affect whether the favored configuration is reached.

\textbf{Argument for result 3.} Context also shifts the occupied equilibrium \(y^{*}\). With the input held fixed, its stability is \(S = [ 3(y^{*})^{2} - \mu]/\gamma\), which changes because it is evaluated at a different equilibrium, not because the intrinsic landscape changes. With nonzero input and \(\mu > 0\), the disfavored well merges with the saddle at a fold (see above). The escape cost of that state and its curvature then vanish together, while \(\sigma\), set by the structural coefficients, remains above 1.

\textbf{Consequences.} Context provides directional bias, whereas plasticity, \(\sigma\) and damping shape the accessibility and dynamics of change. Changes in these permissive properties therefore have limited predictive value for the direction of change unless the context is specified. Slowing down near a fold under contextual bias reflects the impending loss of one state, not optimal plasticity, so marginal stability alone does not locate a system relative to \(P_{\mathrm{opt}}\).

\subsection{Analytical calculations and figure generation}

All figures are computed from the two-element model above. Fig~\ref{fig:2}A is obtained from the closed-form expressions for \(P\) and \(\sigma\), the landscapes in Figs~\ref{fig:1}, \ref{fig:2}B, \ref{fig:2}C, \ref{fig:3}, \ref{fig:4}A and \ref{fig:5} from the exact potential along the synchronized mode without contextual input, and the return curves in Fig~\ref{fig:4}B from the linearized dynamics along that mode. The states reached under contextual input in Figs~\ref{fig:2}C and \ref{fig:5} are the exact equilibria. Minima, barrier heights and the numerical example above were obtained numerically. The code and parameters reproducing these figures and this example are available at \url{https://doi.org/10.5281/zenodo.25691522}~[\hyperlink{ref63}{63}].

The networks drawn in Figs~\ref{fig:1}, \ref{fig:2}B, \ref{fig:2}C, \ref{fig:4}A and \ref{fig:5} are homogeneous networks of seven identical elements with self-coupling \(a\), in which every pair is coupled with weight \(w/6\), so that \(P = 1/(a+w)\) and \(\sigma = w/a\) as in the two-element model. For non-negative coupling, the synchronized mode of a homogeneous network has the same dynamics whatever the number of elements, and its landscape coincides with that of the two-element model up to a constant factor. Seven elements are used because they make the distances between the parts and their coherence visible. Homogeneity is a modeling choice, and in heterogeneous networks the shape of the collective landscape can differ. Internal coherence in the figures is assessed at baseline. It is the correlation between two elements over the whole stationary distribution, without contextual input, in the limit of weak additive white noise that is independent across elements and of equal intensity. For \(\sigma < 1\) it equals \(\sigma/(6-5\sigma)\). For \(\sigma \geq  1\) it tends to 1 as noise vanishes. When \(\sigma > 1\), the stationary distribution includes both collective states, and this value differs from the correlation of small fluctuations around a single occupied state, which is lower than 1. These values depend on the number of elements, whereas the decrease of coherence with \(\sigma\) below threshold does not. Distances between elements are proportional to the standard deviation of their differences at the displayed state, including the effect of the contextual input in Figs~\ref{fig:2}C and \ref{fig:5}, that is, to the inverse square root of the stiffness that opposes these differences.

Parameters are as follows. In Fig~\ref{fig:1}, \(a = 1\), with \(w = 3.44\), 1.75, 0.5 and 0.2 at \(\gamma = 1\), and \(w = 3.44\), 1.306, 0.82 and 0.2 at \(\gamma = 2.2\). In Fig~\ref{fig:2}B, \(a = w = 0.25\), 0.5 and 1. In Fig~\ref{fig:4}, \(a = 1\) and \(\gamma = 1\). From \(T_{0}\) to \(T_{3}\), \(S = 0.75\), 0.375, 0.188 and 0.094, corresponding to \(\sigma = 0.25\), 0.625, 0.813 and 0.906 below threshold and to \(\sigma = 1.48\), 1.21, 1.10 and 1.05 above it. In Fig~\ref{fig:5}, \(a = 0.116\) and \(w = 0.029\) below threshold, and \(a = 1\) and \(w = 3.44\) above it. The self-coupling of the system below threshold was chosen so that the same input leads both systems to the same state.

\subsection{Use of artificial intelligence tools}

Claude (Anthropic) and ChatGPT (OpenAI) were used to assist with mathematical formalization, drafting and revising the text, and writing the code that computes the curves and values shown in Figs~\ref{fig:1}--\ref{fig:5} and the numerical example. The author conceived the figures and prepared their final versions. The author verified every derivation, reviewed and edited all text, and checked the code by running it and comparing its output with the values reported in the article. The author takes full responsibility for the content.

\section{Acknowledgments}

I thank Claudia Delli Colli for valuable discussion of the ideas presented in this paper.

The author conceived the study and developed its concepts, propositions and theoretical argument.

\section{Funding}

The research was supported by ERA-NET NEURON and Istituto Superiore di Sanit\`a, project EnviroMood, and by Istituto Superiore di Sanit\`a, project NeuroDynamics ISS20-6bbea6c1e02b, both to IB. The funders had no role in the preparation, review, or approval of the manuscript, or decision to submit the manuscript for publication.

\section{Competing interests}

The author declares no competing interests.

\section{References}
\begin{enumerate}[leftmargin=2.2em,itemsep=1pt,parsep=0pt]
\small
\item \hypertarget{ref1}{}Scheffer M, Carpenter S, Foley JA, Folke C, Walker B (2001) Catastrophic shifts in ecosystems. Nature 413: 591--596.
\item \hypertarget{ref2}{}Haldane AG, May RM (2011) Systemic risk in banking ecosystems. Nature 469: 351--355.
\item \hypertarget{ref3}{}Hammen C (2005) Stress and depression. Annu Rev Clin Psychol 1: 293--319.
\item \hypertarget{ref4}{}Branchi I (2026) Permissive and instructive causality: integrating biological and environmental factors in mental health. Psychol Med 56: e253.
\item \hypertarget{ref5}{}Abraham WC, Robins A (2005) Memory retention---the synaptic stability versus plasticity dilemma. Trends Neurosci 28: 73--78.
\item \hypertarget{ref6}{}Grossberg S (1980) How does a brain build a cognitive code? Psychol Rev 87: 1--51.
\item \hypertarget{ref7}{}French RM (1999) Catastrophic forgetting in connectionist networks. Trends in Cognitive Sciences 3: 128--135.
\item \hypertarget{ref8}{}McCloskey M, Cohen NJ (1989) Catastrophic interference in connectionist networks: The sequential learning problem. In: Bower GH, editor. Psychology of Learning and Motivation: Academic Press. pp. 109--165.
\item \hypertarget{ref9}{}Branchi I (2026) A theory of plasticity: capacity for change as inverse configurational constraint. \href{https://arxiv.org/abs/2609.25312}{arXiv:2609.25312}.
\item \hypertarget{ref10}{}Beggs JM, Plenz D (2003) Neuronal avalanches in neocortical circuits. J Neurosci 23: 11167--11177.
\item \hypertarget{ref11}{}Chialvo DR (2010) Emergent complex neural dynamics. Nature Physics 6: 744--750.
\item \hypertarget{ref12}{}Kinouchi O, Copelli M (2006) Optimal dynamical range of excitable networks at criticality. Nature Physics 2: 348--351.
\item \hypertarget{ref13}{}Shew WL, Plenz D (2013) The functional benefits of criticality in the cortex. Neuroscientist 19: 88--100.
\item \hypertarget{ref14}{}Muñoz MA (2018) Colloquium: Criticality and dynamical scaling in living systems. Reviews of Modern Physics 90: 031001.
\item \hypertarget{ref15}{}Branchi I (2011) The double edged sword of neural plasticity: increasing serotonin levels leads to both greater vulnerability to depression and improved capacity to recover. Psychoneuroendocrinology 36: 339--351.
\item \hypertarget{ref16}{}Branchi I (2022) Plasticity in mental health: A network theory. Neurosci Biobehav Rev 138: 104691.
\item \hypertarget{ref17}{}Branchi I (2023) A mathematical formula of plasticity: Measuring susceptibility to change in mental health and data science. Neurosci Biobehav Rev 152: 105272.
\item \hypertarget{ref18}{}Branchi I (2026) Quantifying plasticity: A network-based framework linking structure to dynamical regimes. Neurosci Biobehav Rev 187: 106765.
\item \hypertarget{ref19}{}Delli Colli C, Viglione A, Giuliani A, Branchi I (2025) Anticipating depression trajectories by measuring plasticity and change through symptom network dynamics. Eur Psychiatry 68: e128.
\item \hypertarget{ref20}{}Delli Colli C, Chiarotti F, Campolongo P, Giuliani A, Branchi I (2024) Towards a network-based operationalization of plasticity for predicting the transition from depression to mental health. Nature Mental Health 2: 200--208.
\item \hypertarget{ref21}{}Delli Colli C, Viglione A, Poggini S, Cirulli F, Chiarotti F, et al. (2025) A network-based analysis anticipates time to recovery from major depression revealing a plasticity by context interplay. Transl Psychiatry 15: 32.
\item \hypertarget{ref22}{}Delli Colli C, Viglione A, Poggini S, Branchi I (2026) Network-based assessment of plasticity predicts vulnerability to depressive symptomatology in healthy individuals. J Affect Disord 412: 122129.
\item \hypertarget{ref23}{}Pikovsky A, Politi A (2016) Lyapunov Exponents: A Tool to Explore Complex Dynamics: Cambridge University Press.
\item \hypertarget{ref24}{}Holling CS (1973) Resilience and stability of ecological systems. Annual Review of Ecology and Systematics 4: 1--23.
\item \hypertarget{ref25}{}Kuznetsov YA (2023) Elements of Applied Bifurcation Theory: Springer.
\item \hypertarget{ref26}{}Bak P, Tang C, Wiesenfeld K (1987) Self-organized criticality: An explanation of the 1/f noise. Physical Review Letters 59: 381--384.
\item \hypertarget{ref27}{}Beggs JM (2022) The Cortex and the Critical Point: Understanding the Power of Emergence. The MIT Press.
\item \hypertarget{ref28}{}Bak P (1996) How Nature Works: The Science of Self-Organized Criticality: Copernicus (Springer).
\item \hypertarget{ref29}{}Cavagna A, Cimarelli A, Giardina I, Parisi G, Santagati R, et al. (2010) Scale-free correlations in starling flocks. Proceedings of the National Academy of Sciences of the United States of America 107: 11865--11870.
\item \hypertarget{ref30}{}Branchi I (2026) The other side of plasticity: when change turns inside. \href{https://arxiv.org/abs/2612.37413}{arXiv:2612.37413}.
\item \hypertarget{ref31}{}Beggs JM (2008) The criticality hypothesis: how local cortical networks might optimize information processing. Philos Trans A Math Phys Eng Sci 366: 329--343.
\item \hypertarget{ref32}{}Turrigiano GG (2008) The self-tuning neuron: synaptic scaling of excitatory synapses. Cell 135: 422--435.
\item \hypertarget{ref33}{}Turrigiano GG, Nelson SB (2004) Homeostatic plasticity in the developing nervous system. Nat Rev Neurosci 5: 97--107.
\item \hypertarget{ref34}{}May RM (1972) Will a large complex system be stable? Nature 238: 413--414.
\item \hypertarget{ref35}{}Deco G, Jirsa VK (2012) Ongoing cortical activity at rest: criticality, multistability, and ghost attractors. J Neurosci 32: 3366--3375.
\item \hypertarget{ref36}{}Hellyer PJ, Scott G, Shanahan M, Sharp DJ, Leech R (2015) Cognitive flexibility through metastable neural dynamics is disrupted by damage to the structural connectome. Journal of Neuroscience 35: 9050--9063.
\item \hypertarget{ref37}{}Carhart-Harris RL, Friston KJ (2019) REBUS and the Anarchic Brain: Toward a Unified Model of the Brain Action of Psychedelics. Pharmacol Rev 71: 316--344.
\item \hypertarget{ref38}{}Hohenberg PC, Halperin BI (1977) Theory of dynamic critical phenomena. Reviews of Modern Physics 49: 435--479.
\item \hypertarget{ref39}{}Thom R (1975) Structural Stability and Morphogenesis: An Outline of a General Theory of Models. Fowler DH, translator. Reading, MA: W. A. Benjamin.
\item \hypertarget{ref40}{}Poston T, Stewart I (1978) Catastrophe theory and its applications. London: Pitman.
\item \hypertarget{ref41}{}van de Leemput IA, Wichers M, Cramer AOJ, Borsboom D, Tuerlinckx F, et al. (2014) Critical slowing down as early warning for the onset and termination of depression. Proceedings of the National Academy of Sciences of the United States of America 111: 87--92.
\item \hypertarget{ref42}{}van der Maas HLJ, Waldorp L (2026) Analytical bifurcation analysis of mean-field Ising models reveals connectivity as a risk factor for psychopathology. Journal of Mathematical Psychology 128: 102968.
\item \hypertarget{ref43}{}Mézard M, Parisi G, Virasoro MA (1987) Spin glass theory and beyond: an introduction to the replica method and its applications. Singapore: World Scientific.
\item \hypertarget{ref44}{}Landau L (1937) On the theory of phase transitions. Zhurnal Eksperimental'noi i Teoreticheskoi Fiziki 7: 19--32.
\item \hypertarget{ref45}{}Scheffer M, Bascompte J, Brock WA, Brovkin V, Carpenter SR, et al. (2009) Early-warning signals for critical transitions. Nature 461: 53--59.
\item \hypertarget{ref46}{}Scheffer M, Carpenter SR, Lenton TM, Bascompte J, Brock W, et al. (2012) Anticipating critical transitions. Science 338: 344--348.
\item \hypertarget{ref47}{}Delecroix C, van Nes EH, Scheffer M, van de Leemput IA (2024) Monitoring resilience in bursts. Proceedings of the National Academy of Sciences of the United States of America 121: e2407148121.
\item \hypertarget{ref48}{}van Beers JJ, Scheffer M, Solanki P, van de Leemput IA, van Nes EH, et al. (2026) Early warning signals for loss of control in complex systems. Proc Natl Acad Sci U S A 123: e2608847123.
\item \hypertarget{ref49}{}Kéfi S, Dakos V, Scheffer M, van Nes EH, Rietkerk M (2013) Early warning signals also precede non-catastrophic transitions. Oikos 122: 641--648.
\item \hypertarget{ref50}{}Dakos V, Carpenter SR, van Nes EH, Scheffer M (2015) Resilience indicators: prospects and limitations for early warnings of regime shifts. Philosophical Transactions of the Royal Society B: Biological Sciences 370: 20130263.
\item \hypertarget{ref51}{}Dakos V, Boulton CA, Buxton JE, Abrams JF, Arellano-Nava B, et al. (2024) Tipping point detection and early warnings in climate, ecological, and human systems. Earth System Dynamics 15: 1117--1135.
\item \hypertarget{ref52}{}Scheffer M, Carpenter SR (2003) Catastrophic regime shifts in ecosystems: linking theory to observation. Trends in Ecology \& Evolution 18: 648--656.
\item \hypertarget{ref53}{}Friedkin NE, Johnsen EC (1990) Social influence and opinions. Journal of Mathematical Sociology 15: 193--206.
\item \hypertarget{ref54}{}Dalege J, Borsboom D, van Harreveld F, van der Maas HLJ (2018) The Attitudinal Entropy (AE) framework as a general theory of individual attitudes. Psychological Inquiry 29: 175--193.
\item \hypertarget{ref55}{}Branchi I (2024) Uncovering the determinants of brain functioning, behavior and their interplay in the light of context. Eur J Neurosci 60: 4687--4706.
\item \hypertarget{ref56}{}Poole B, Lahiri S, Raghu M, Sohl-Dickstein J, Ganguli S. Exponential expressivity in deep neural networks through transient chaos; 2016. pp. 3360--3368.
\item \hypertarget{ref57}{}Schoenholz SS, Gilmer J, Ganguli S, Sohl-Dickstein J. Deep information propagation; 2017.
\item \hypertarget{ref58}{}McEwen BS (1998) Protective and damaging effects of stress mediators. New England Journal of Medicine 338: 171--179.
\item \hypertarget{ref59}{}Li N, Cruz J, Chien CS, Sojoudi S, Recht B, et al. (2014) Robust efficiency and actuator saturation explain healthy heart rate control and variability. Proc Natl Acad Sci U S A 111: E3476--3485.
\item \hypertarget{ref60}{}van Rijen HVM, Eckardt D, Degen J, Theis M, Ott T, et al. (2004) Slow Conduction and Enhanced Anisotropy Increase the Propensity for Ventricular Tachyarrhythmias in Adult Mice With Induced Deletion of Connexin43. Circulation 109: 1048--1055.
\item \hypertarget{ref61}{}Branchi I (2026) The Interface as a Privileged Level of Organization in Life Sciences: Implications for Control and Causation in Complex Systems. Biological Theory 21: 26--36.
\item \hypertarget{ref62}{}Lohmiller W, Slotine J-JE (1998) On contraction analysis for non-linear systems. Automatica 34: 683--696.
\item \hypertarget{ref63}{}Branchi I (2026) Code for: Plasticity, dynamical stability, and criticality as distinct coordinates of change. Version 2.0.0. Zenodo. \url{https://doi.org/10.5281/zenodo.25691522}.
\end{enumerate}

\end{document}